\pdfoutput=1
\documentclass[letterpaper,twocolumn,10pt]{article}
\usepackage{usenix-2020-09}

\usepackage{tikz}
\usepackage{amsmath}
\usepackage{pifont}

\usepackage[OT1]{fontenc}
\usepackage{algorithm}
\usepackage{algorithmicx}
\usepackage[noend]{algpseudocode}
\usepackage{textcomp}
\usepackage{booktabs}
\usepackage{comment}
\usepackage{wrapfig}
\usepackage{xcolor}
\usepackage{graphicx}
\usepackage{array}
\usepackage{multicol}
\usepackage{afterpage}
\usepackage{float}
\usepackage{listings}
\usepackage{multirow}
\usepackage{xspace}
\usepackage{enumitem}
\usepackage{fancyhdr}
\usepackage{amsfonts}
\usepackage{amssymb}
\usepackage{amsthm}
\newtheorem{proposition}{Proposition}[section]
\usepackage{url}
\usepackage{dirtree}

\usetikzlibrary{tikzmark}
\usetikzlibrary{arrows.meta}

\usepackage{makecell}

\usepackage[utf8]{inputenc}
\usepackage{newunicodechar}
\usepackage{lineno}

\usepackage{xurl}

\def\BibTeX{{\rm B\kern-.05em{\sc i\kern-.025em b}\kern-.08em T\kern-.1667em\lower.7ex\hbox{E}\kern-.125emX}}

\usepackage{cleveref}
\crefformat{chapter}{\S#2#1#3}
\crefformat{section}{\S#2#1#3}
\crefformat{subsection}{\S#2#1#3}
\crefformat{subsubsection}{\S#2#1#3}

\usepackage{subcaption}

\graphicspath{{figures/}}
\newcommand{\phm}[1]{\vspace{.4em}
\noindent
\textbf{#1}\hspace{.5em}}

\newcommand{\sys}{SpecSched\xspace}

\renewcommand{\@}[1]{\mathcal{#1}}

\newcommand{\Stage}[0]{\@S}

\newcommand{\Alloc}{\@A}

\begin{document}

\title{\sys: A Coordinated Speculative Decoding Control Plane for
Multi-Agent Workflows on Edge GPUs
}
\author{%
{\rm Tianao Li}$^{1\dagger}$\quad
{\rm Yizhou Luo}$^{1}$\quad
{\rm Yanbo Wang}$^{1}$\quad
{\rm Yuxuan Wang}$^{1}$\quad
{\rm Chen Chen}$^{1*}$\\[0.4em]
{\rm Qinbin Li}$^{2}$\quad
{\rm Shixuan Sun}$^{1}$\quad
{\rm Quan Chen}$^{1}$\quad
{\rm Minyi Guo}$^{1}$\\[0.6em]
$^{1}$Shanghai Jiao Tong University\qquad $^{2}$Huazhong University of Science and Technology
}

\maketitle
\begingroup
\renewcommand{\thefootnote}{\fnsymbol{footnote}}%
\footnotetext[2]{Work done during an internship at Shanghai Jiao Tong University.}%
\footnotetext[1]{Corresponding author (chen-chen@sjtu.edu.cn).}%
\endgroup
\begin{abstract}
Agentic workflows run as DAGs of dependent LLM calls, increasingly on a single on-device GPU where only a handful of calls are active at once and speculative decoding turns idle compute into lower latency.
Existing systems size its key knob, the per-step verification budget, locally---per call or per batch---for token throughput or per-request latency.
On a workflow this is the wrong objective: a join waits for its slowest branch, and co-running workflows that share every decoding step suffer unequal slowdowns or lose their priority.
Serving workflow-level goals is hard because they are defined over whole workflows while budgets are committed every decoding step: scoring an allocation forward would mean knowing which branch turns out critical and searching every later step.
We present \sys, a speculation control plane that solves this backwards: it asks what one more verified token is worth to the serving objective and propagates that worth back to the decision at hand.
The resulting score, a candidate's \emph{marginal workflow benefit}, is global in meaning yet evaluated within the current step, and the objective enters only as chain-rule weights, so one greedy allocator serves completion time, priority, and fairness.
Built on \texttt{llama.cpp}, \sys shortens mean workflow completion time by $1.22\times$--$1.24\times$ over EAGLE-3 on RTX~5090 and DGX Spark, comes within $4.8\%$ of a hindsight-optimal schedule, and cuts high-priority and worst-case slowdowns by up to $54\%$ and $48\%$.
\end{abstract}

\section{Introduction}
\label{sec:intro}

Agentic workflows for multi-step reasoning and private document analysis organize specialized LLM calls into a directed acyclic graph (DAG) of dependent stages, as in LATS~\cite{lats}, GoT~\cite{got}, and MoA~\cite{moa} (\Cref{fig:mas_workflows}).
To keep sensitive data local, users and enterprises increasingly run them on a single on-device GPU---from AI PCs (RTX~5090) to desktop workstations (DGX Spark~\cite{nvidia_dgx_spark})---backed by vendor~\cite{ms_foundry_local,amd_gaia,intel_ai_playground,nvidia_rtx_agents,nvidia_rtx_anythingllm} and open-source~\cite{anythingllm,langgraph,edgeagent,fasttts} stacks.
What their users wait for is the final answer, not the next token.
Serving therefore has workflow-level goals: minimize each workflow's job completion time (JCT) and, when several workflows share the GPU, such as a foreground assistant beside background agents, keep their slowdowns fair or protect the urgent one (\S\ref{sec:research_background}).

Dependencies leave only a few calls active at a time (\Cref{tab:mas_workloads}), so memory-bound autoregressive decoding leaves most of the GPU's compute idle (\S\ref{sec:bg_speculative_decoding}).
Speculative decoding (SD) turns this idle compute into lower latency~\cite{leviathan2023fast,chen2023speculative}: in modern \emph{tree-based} SD~\cite{specinfer,medusa,sequoia,eagle1,eagle2,eagle3}, a draft model proposes a token tree per call and the target model verifies a chosen subset in one parallel pass.
The size of that subset, the \emph{verification budget}, is the central knob.
Too small a budget truncates drafts the target would accept; too large a budget wastes verification on candidates past the first rejection and lengthens the shared step that every co-batched call waits for (\Cref{fig:sd_principle_budget}).

Existing systems tune this budget locally, for the progress of a call or the throughput and latency of a batch~\cite{eagle2,eagle3,opttree,pearl,adaserve,adaspec,echo}.
On a workflow, local objectives have two consequences (\S\ref{subsec:existing_solution}).
\emph{Within a workflow}, a join waits for its slowest parent, so budget spent on a branch with slack buys token throughput but delays the \emph{critical path}: favoring such a branch in a GoT sub-workflow made the workflow $9.4\%$ slower than an equal split.
\emph{Across workflows}, budgets set by step-level signals do not translate into completion times: equal budgets left two co-running workflows with slowdowns of $1.91\times$ and $1.50\times$, and a sixfold budget for an urgent workflow made it about $19\%$ slower.

For agentic workflows, budget control is therefore not a local engine algorithm but a global coordination problem.
Like an OS scheduler, the system needs a \emph{speculation control plane} between agent frameworks, which see DAGs, and inference engines, which see live batches, providing \emph{thread-like coordination} \cite{scheduler_activations,ousterhout_cosched}that advances the calls holding up a workflow and \emph{process-like isolation}\cite{linux_cfs,resource_containers} that bounds interference among workflows.
Unlike CPU time, however, a budget is not a resource granted to a call but extra work added to a step that all co-batched calls wait for, so its value can be judged only by modeling its end-to-end effect.

Modeling and optimizing that effect directly poses three challenges (\S\ref{sec:insight_challenges}).
(1)~\emph{The critical path is unknown}: conditional refinements and variable output lengths decide which branch finishes last, and reallocation can itself change it.
(2)~\emph{The search space explodes}: each step's allocation changes which calls run later, so plans span all calls and steps, far beyond what a decoding step of tens of milliseconds can search.
(3)~\emph{Every objective needs a mechanism of its own}: JCT, priority, and fairness are different functions of completion times, and a hand-crafted local rule per objective turns each objective, or even each priority weight, into a separate derivation rather than a parameter.

We present \sys, a speculation control plane for agentic workflows on a single GPU (\S\ref{sec:sys_architecture}).
All three challenges bind a controller that reasons forward---proposing an allocation, then predicting what it does to every later batch and join.
\sys reasons backwards instead: it asks what one more verified token is worth to the serving objective and propagates that worth back to the decision at hand, which leaves the score global in meaning but local to compute.
That score is a candidate's \emph{marginal workflow benefit}: the completion time it saves for its workflow, net of the delay it adds to every workflow in the step.
Three design choices make this tractable, each resolving one challenge.
First, to avoid searching across steps, \sys drops future steps---a step's end-to-end effect is dominated by the current one along the critical path---and allocates each step with a single marginal-benefit greedy pass (\S\ref{sec:workflow_benefits}).
Second, it needs only each call's probability of lying on the critical path, estimated from distributions of remaining work indexed by agent role and DAG depth rather than by guessing the future DAG (\S\ref{sec:perf_modeling}).
Third, to compare workflows that share no resource, \sys makes the marginal benefit itself the common currency: the serving objective enters only as chain-rule weights, so JCT, priority, and fairness become three weightings of one solver, and a new objective means a new weight rather than a new allocator (\S\ref{sec:multi_obj_policy}).

We implement \sys in ${\sim}4.5\text{K}$ LoC on \texttt{llama.cpp}~\cite{llamacpp}; frameworks integrate it by tagging calls with their workflow, role, and parents in under $20$ LoC (\S\ref{sec:impl}).
On held-out LATS, GoT, and MoA workflows over HotpotQA~\cite{hotpotqa}, FinQA~\cite{finqa}, and GovReport~\cite{govreport}, on RTX~5090 (Qwen3-14B) and DGX Spark (Gemma4-31B), \sys reduces mean JCT by $1.22\times$--$1.24\times$ over EAGLE-3 and $1.17\times$--$1.23\times$ over the dynamic baselines, and trails a hindsight-optimal schedule by only $4.8\%$.
With co-running workflows, it cuts high-priority slowdown by $39\%$--$54\%$ and worst-case slowdown by $36\%$--$48\%$ over EAGLE-3, at under $0.6$\,ms of control overhead per step (\S\ref{sec:eval}).
We make three contributions:
\begin{itemize}[leftmargin=*,nosep]
\item We show that verification budgets in agentic workflows are a global coordination problem: local objectives delay the critical path within a workflow and break fairness and priority across workflows (\S\ref{sec:background}--\S\ref{sec:motivation}).
\item We design \sys, which allocates budgets by marginal workflow benefit and estimates critical-path probabilities from role- and depth-indexed distributions, and we show that JCT, priority, and fairness are three weightings of one greedy allocator, so a new objective changes the weight rather than the allocation mechanism (\S\ref{sec:sys_architecture}--\S\ref{sec:multi_obj_policy}).
\item We implement \sys in \texttt{llama.cpp} and demonstrate consistent gains in workflow completion time, priority, and fairness on RTX~5090 and DGX Spark (\S\ref{sec:impl}--\S\ref{sec:eval}).
\end{itemize}

\section{Background}
\label{sec:background}

\subsection{Agentic Workflows on a Single GPU}
\label{sec:research_background}

\begin{table}[t]
    \centering
    \scriptsize
    \setlength{\tabcolsep}{3.0pt}
    \begin{tabular}{llccc}
        \toprule
        \textbf{Workflow} & \textbf{Agent Roles} & \textbf{Stages} & \textbf{Calls} & \textbf{Avg. Active Calls} \\
        \midrule
        \textbf{LATS}~\cite{lats} & \texttt{gen}, \texttt{eval}, \texttt{sel}, \texttt{refl}, \texttt{sim}, \texttt{ans} & $7$--$13$ & $15$--$45$ & $3.07$ \\
        \textbf{GoT}~\cite{got} & \texttt{gen}, \texttt{eval}, \texttt{impr}, \texttt{aggr}, \texttt{ans} & $5$--$21$ & $15$--$49$ & $2.93$ \\
        \textbf{MoA}~\cite{moa} & \texttt{gen}, \texttt{impr}, \texttt{ans} & $3$--$5$ & $7$--$17$ & $3.22$ \\
        \bottomrule
    \end{tabular}
    \vspace{-5pt}
    \caption{Three representative workflows on HotpotQA~\cite{hotpotqa}, FinQA~\cite{finqa}, and GovReport~\cite{govreport}: they differ widely in size, yet all keep about three calls active.}
    \label{tab:mas_workloads}
    \vspace{-12pt}
\end{table}

\begin{figure}[t]
    \centering
    \begin{minipage}{0.94\columnwidth}
        \begin{subfigure}[t]{0.33\linewidth}
            \centering
            \includegraphics[width=\linewidth]{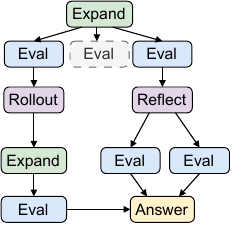}
            \caption{LATS~\cite{lats}}
            \label{fig:mas_workflows_lats}
        \end{subfigure}%
        \hfill
        \begin{subfigure}[t]{0.30\linewidth}
            \centering
            \includegraphics[width=\linewidth]{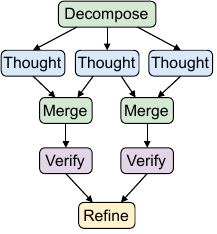}
            \caption{GoT~\cite{got}}
            \label{fig:mas_workflows_got}
        \end{subfigure}%
        \hfill
        \begin{subfigure}[t]{0.31\linewidth}
            \centering
            \includegraphics[width=\linewidth]{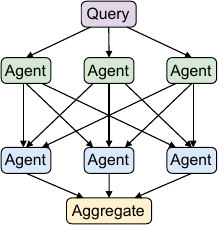}
            \caption{MoA~\cite{moa}}
            \label{fig:mas_workflows_moa}
        \end{subfigure}
    \end{minipage}
    \vspace{-6pt}
    \caption{Representative agentic workflow DAGs: (a) Language Agent Tree Search (LATS)~\cite{lats}, (b) Graph of Thoughts (GoT)~\cite{got}, and (c) Mixture-of-Agents (MoA)~\cite{moa}.}
    \label{fig:mas_workflows}
    \vspace{-14pt}
\end{figure}

\phm{Agentic workflows.}
An agentic \emph{workflow} coordinates multiple LLM calls to complete one task, such as reasoning over private documents~\cite{parrot,agentix,llmsched,edgeagent}: calls decompose the task, verify intermediate results, or synthesize an answer.
Unrolling refinement rounds into distinct calls yields a directed acyclic graph (DAG) whose edges are data dependencies (\Cref{fig:mas_workflows}).
A join waits for all of its parents: in MoA, the three agents of a layer run concurrently, but the next layer starts only after all three finish.
Even workflows with tens of calls therefore keep only about three calls active at a time (\Cref{tab:mas_workloads}).

\phm{On-device execution.}
Privacy concerns and offline autonomy motivate running these workflows on user-controlled devices~\cite{edge_agents_survey,edgeagent,privategpt,powerinfer,llmnpu}.
Hardware vendors now ship on-device agent stacks: NVIDIA's DGX Spark playbook~\cite{nvidia_spark_multiagent} runs a supervisor that coordinates coding, retrieval, and vision agents; AMD's GAIA~\cite{amd_gaia} packages local agents for document search, coding, and file operations; and Intel's AI Playground~\cite{intel_ai_playground} drives tool-based media workflows, such as Blender, from local chat.

\phm{Serving objectives.}
Time to first token (TTFT) and time per output token (TPOT) are the standard serving metrics~\cite{distserve,adaserve}, but they describe a single call, whereas the user of an agentic workflow waits for its final answer, including the time finished calls spend waiting at joins~\cite{parrot,agentix,ayo}.
Serving objectives thus move to the workflow level on two fronts.
\emph{Intra-workflow serving} minimizes each workflow's end-to-end completion time (JCT).
\emph{Inter-workflow serving} governs workflows that share one GPU, where speeding up one can delay another, and measures each workflow's \emph{slowdown}: shared JCT divided by solo JCT~\cite{themis,mise_fair}.
\emph{Fairness} treats co-running workflows as equally important and reduces the worst slowdown and the slowdown gap, as recent agent schedulers do to keep long programs from starving~\cite{justitia,agentix}.
\emph{Priority} protects an urgent workflow, as personal agents increasingly run foreground interactions beside background proactive tasks on one device~\cite{agentxpu} and serving platforms expose priority classes for shared GPUs~\cite{redhat_priority_serving,argo_workflow_priority}.

\subsection{Speculative Decoding and Budget Control}
\label{sec:bg_speculative_decoding}
\label{sec:bg_budget_policies}
Dependencies thus keep a workflow's concurrency at a handful of calls (\Cref{tab:mas_workloads}): enough for branches to compete for every decoding step, yet far from the dozens of requests that fill a cloud batch.
In autoregressive decoding, each active call contributes just one token per step, so such a batch performs little computation.
For example, it remains heavily memory-bound even at a batch size of \(16\) on an Apple M4~\cite{edgeagent}, leaving compute capacity unused.

\begin{figure}[t]
    \centering
    \edef\sdpanelheight{\the\dimexpr0.35\columnwidth\relax}
    \begin{minipage}[t]{0.49\columnwidth}
        \vspace{0pt}\centering
        \includegraphics[height=\sdpanelheight]{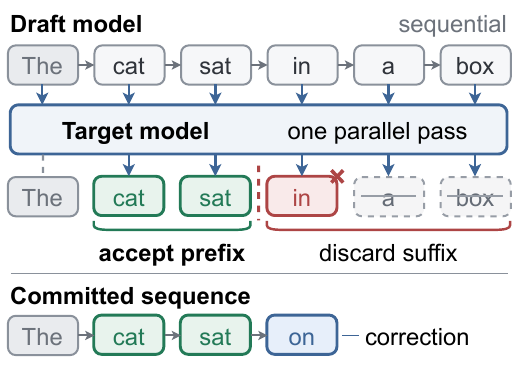}
        \caption{In Speculative Decoding, the target model verifies all draft tokens in one parallel pass and preserves its distribution via rejection sampling.}
        \label{fig:sd_principle_tree}
        \label{fig:sd_principle}
    \end{minipage}\hspace{10pt}
    \begin{minipage}[t]{0.41\columnwidth}
        \vspace{0pt}\centering
        \includegraphics[trim=5bp 4bp 1bp 4bp,clip,height=\sdpanelheight]{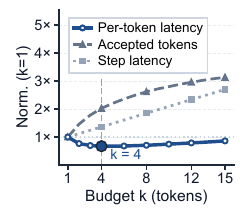}
        \caption{Budget sweep from autoregressive.Step latency grows linearly, while the gain of accepted token declines. Per-token latency is lowest at \(k=4\).}
        \label{fig:sd_principle_budget}
    \end{minipage}
    \vspace{-10pt}
\end{figure}

\phm{Speculative decoding.}
Speculative decoding uses this spare compute to generate multiple tokens per target-model pass while preserving the autoregressive output distribution~\cite{leviathan2023fast,chen2023speculative}, as illustrated in~\Cref{fig:sd_principle_tree}.
On an RTX~4090, verifying \(60\) candidates took as long as decoding one token~\cite{dovetail}. On an Apple M2 Ultra, speculative decoding achieved \(1.94\times\) the autoregressive throughput for a single request~\cite{redrafter}.

\phm{A key knob: verification budget.}
The verification budget \(k\) controls how many candidates the target model verifies per call in each step, and more is not always better.
A small budget may truncate a draft prefix that the target would accept, limiting progress per pass; a large budget may include candidates beyond the first rejection, which add verification time but no output token.
We vary \(k\) while running Qwen3-14B on MT-Bench~\cite{mtbench} using a single RTX~5090 GPU. 
As~\Cref{fig:sd_principle_budget} shows, per-token latency falls to a minimum at \(k=4\), then rises as verification time grows faster than the number of accepted tokens per step.

\section{Motivation}
\label{sec:motivation}

\subsection{Limitations of Existing Works}
\label{subsec:motivation_exploration}
\label{subsec:existing_solution}

\phm{Existing policies target only local objectives.}
The diminishing token gains and rising step cost in~\Cref{fig:sd_principle_budget} motivate adapting verification budget and which continuations to explore (in tree-based methods, tree shape determines which continuations are verified together~\cite{specinfer,medusa,eagle1,sequoia}).
Regarding adapting the knobs, there are \emph{three} lines of work.
\emph{First}, call-progress policies adapt the draft to the current call~\cite{eagle2,opttree,pearl}: EAGLE-3~\cite{eagle3} uses draft confidence to select likely continuations within a fixed per-call budget.
\emph{Second}, SLO-aware policies adapt speculation to each request's latency target: AdaServe~\cite{adaserve} prioritizes requests that must commit more tokens to meet their TPOT targets, then allocates the remaining budget by estimated acceptance probability.
\emph{Third}, batch-level policies size or divide the verification budget of a whole batch~\cite{tetris,goodspeed}: AdaSpec~\cite{adaspec} picks one speculation length for the batch from a cost model of batch and context tokens, and ECHO~\cite{echo} splits a fixed per-step token cap by draft confidence.
All three optimize local objectives, which has two consequences for agentic workflows.

\begin{figure}[t]
    \centering
    \includegraphics[width=0.95\linewidth]{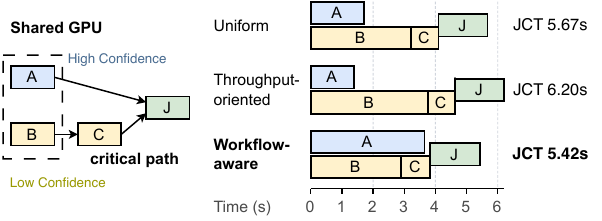}
    \vspace{-10pt}
    \caption{GoT timelines at a fixed total verification budget on RTX~5090 (Qwen3-14B). Left: The join waits for both call \(A\) and the chain \(B\to C\); $B$ and $C$ lie in the critical path while $A$ does not. Right top: an equal split finishes in \(5.67\)\,s. Right middle: favoring the higher-acceptance call \(A\) delays the chain and finishes in \(6.20\)\,s. Right bottom: favoring \(B\) starts \(C\) earlier and finishes in \(5.42\)\,s.}
    \label{fig:case_study_gantt_merged}
    \label{fig:case_study}
    \vspace{-10pt}
\end{figure}

\begin{figure}[t]
    \centering
    \includegraphics[width=0.95\linewidth]{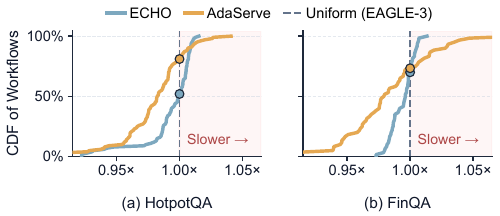}
    \vspace{-5pt}
    \caption{CDFs of per-workflow completion time on HotpotQA~\cite{hotpotqa} and FinQA~\cite{finqa} on RTX~5090 (Qwen3-14B). Each JCT is divided by the same workflow's JCT under uniform EAGLE-3. Values to the right of the dashed line at \(1\times\) indicate slower completion; the annotations give the median ratio and the fraction of workflows that slowed down.}
    \label{fig:motivation_m1}
    \vspace{-10pt}
\end{figure}

\phm{Consequence 1: local verification budget control leads to suboptimal intra-workflow execution performance.}
These policies pick candidates by the progress or latency of a call or batch, but ignore the workflow's \emph{critical path}, the chain of dependent calls that determines when the workflow finishes.
In a GoT sub-workflow at a fixed total budget, favoring the branch that accepted more draft tokens raised token throughput yet finished \(9.4\%\) \emph{later} than an equal split, because that branch was already ahead of the one the join was waiting for (\Cref{fig:case_study_gantt_merged}).
The effect is not a corner case: against uniform EAGLE-3 on HotpotQA and FinQA, both AdaServe~\cite{adaserve} and ECHO~\cite{echo} delay a substantial share of workflows---\(48\%\) of them under ECHO on HotpotQA (\Cref{fig:motivation_m1}).
Higher local progress thus does not reliably translate into faster workflow completion.

\begin{figure}[t]
    \centering
    \begin{subfigure}[t]{0.45\columnwidth}
        \centering
        \includegraphics[width=\linewidth]{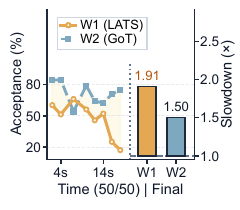}
        \caption{Fairness: Equal budget shares, unequal workflow slowdowns.}
        \label{fig:motivation_m2_interference}
    \end{subfigure}\hfill
    \begin{subfigure}[t]{0.45\columnwidth}
        \centering
        \includegraphics[width=\linewidth]{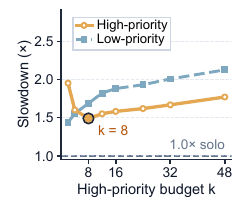}
        \caption{Priority: More budget can delay even the favored workflow.}
        \label{fig:motivation_m2_policies}
    \end{subfigure}
    \vspace{-5pt}
    \caption{Local budget control under fairness and priority goals on one RTX~5090. (a)~With a 50/50 split, the lines track draft acceptance over time; the bars give each workflow's final JCT divided by its solo JCT. (b)~Both slowdowns rise as the high-priority budget grows from \(8\) to \(48\) candidates per call. The dashed line marks solo performance.}
    \label{fig:motivation_m2}
    \vspace{-12pt}
\end{figure}

\phm{Consequence 2: local verification budget control leads to suboptimal inter-workflow scheduling performance.}
Fairness and priority (\S\ref{sec:research_background}) are both defined by when co-running workflows finish, yet local policies decide from step-level signals---draft confidence, spare verification capacity---that say nothing about completion times.
For \emph{fairness}, the natural local rule splits each step's budget equally, but equal budgets are not equal progress: a workflow that accepts fewer candidates needs more shared steps for the same work.
An equal split between LATS and GoT slowed LATS by \(1.91\times\) against running alone and GoT by only \(1.50\times\) (\Cref{fig:motivation_m2_interference}).
For \emph{priority}, the natural local rule enlarges the urgent workflow's trees---but it also waits through the longer verification it caused, so more budget pays off only if it saves enough later steps.
Raising a high-priority workflow's per-call budget sixfold slowed it by \(19\%\) and delayed its peer as well (\Cref{fig:motivation_m2_policies}).

\phm{Summary and insight: a speculation control plane that coordinates calls and isolates workflows.}
Treating budget control as a local engine algorithm thus starves the critical path within a workflow and distorts slowdowns across workflows---it is instead a global coordination problem.
Serving needs a speculation control plane providing \emph{thread-like coordination}, advancing the calls that hold up a workflow, and \emph{process-like isolation}, bounding interference among co-running ones.
Unlike CPU time, though, a verification budget is not a resource handed to a call but extra work it adds to a step every co-batched call waits for.
Granting budget expands demand rather than dividing supply, so a budget cannot be judged by itself; its end-to-end effect has to be modeled, as we formulate next.

\subsection{Problem Formulation and Challenges}
\label{sec:insight_challenges}
\phm{Problem formulation.}
To ground this global control plane, we formulate $M$ co-running workflows as an optimization problem over their end-to-end completion times.
Let \(\mathbf{X}=[x_{i,t}]\) denote a budget plan: \(x_{i,t}\) caps the number of candidates call \(i\) may verify at step \(t\), and column \(\mathbf{x}_t\) collects the budgets for that step.
The ideal allocation solves:
\begin{align}
  \min_{\mathbf{X}}\quad & \Phi\bigl(T_1(\mathbf{X}),\ldots,T_M(\mathbf{X})\bigr)
    \label{eq:global_formulation} \\
  \text{s.t.}\quad & T_w(\mathbf{X}) = \max_{\pi\in\Pi_w}\sum_{u\in\pi} t_u(\mathbf{X}),\quad w=1,\ldots,M,
    \label{eq:workflow_jct} \\
  & t_u(\mathbf{X}) = \frac{\tau_t(\mathbf{x}_t)}{g_{i,t}(x_{i,t})}.
    \label{eq:token_time}
\end{align}
\Cref{eq:global_formulation} states the serving objective \(\Phi\): single-workflow JCT, or a priority or fairness objective over co-running workflows' completion times.
\Cref{eq:workflow_jct} gives workflow~$w$'s JCT as the duration of its longest root-to-sink path $\pi \in \Pi_w$, where $u \in \pi$ ranges over all output tokens emitted by the calls along~$\pi$\footnote{We unfold calls along $\pi$ into their emitted token sequence;
prompt prefill is invariant to $\mathbf{X}$ under lossless verification,
while concurrent prefill interference is captured in $\tau_t$.}
\Cref{eq:token_time} gives the amortized time of a token \(u\) committed by call \(i\) at step \(t\): the shared GPU step time \(\tau_t\) divided by the number of tokens \(g_{i,t}\) that call commits.

Solving~\Cref{eq:global_formulation} directly would take two steps.
It would first obtain the workflow dependencies and estimate, for every candidate allocation, the step time \(\tau_t\) and the per-call token gain \(g_{i,t}\).
It would then use these estimates to predict each workflow's completion time and select the feasible budget plan that minimizes \(\Phi\).
Neither step is practical online (Challenges 1 and 2), and supporting more than one serving objective adds a third difficulty (Challenge 3).

\phm{Challenge 1: the controller does not know which path is critical.}
\emph{First}, the future step time \(\tau_t\) depends on which calls and newly ready prefills will share the GPU.
\emph{Second}, the token gain \(g_{i,t}\) is known only after the target model verifies the draft.
\emph{Third}, and most importantly, even exact values of \(\tau_t\) and \(g_{i,t}\) would not reveal which path in~\Cref{eq:workflow_jct} will determine completion.
For instance, a branch that looks short now may trigger another refinement round and finish last.
Even with fixed dependencies, a join waits for its slowest parent, so budget pays off only on the branch that is, or becomes, critical, and shifting budget between branches can change which one that is.
The controller must therefore decide which branch to advance before knowing which path in \(\Pi_w\) will be critical.

\phm{Challenge 2: the search space grows exponentially with the number of steps.}
Existing batch schedulers already choose budgets jointly for the calls in one step~\cite{echo,tetris}.
The objective in~\Cref{eq:global_formulation}, however, depends on the entire budget matrix \(\mathbf{X}\): each column \(\mathbf{x}_t\) determines how far calls advance and thus which calls still need service in later columns.
Even with only three active calls and four budget choices each, ten steps admit \((4^3)^{10}>10^{18}\) distinct plans.
This combinatorial explosion rules out enumeration inside a decoding step of tens of milliseconds, even for an oracle that could score any one plan exactly.

\phm{Challenge 3: every objective needs a mechanism of its own.}
A serving system supports more than one objective: minimize a workflow's completion time, protect a high-priority workflow, or keep slowdowns comparable.
Each is a function of workflow completion times, and the usual way to enforce one inside a decoding step is to hand-craft a local rule for it: shares for fairness~\cite{drf,vtc}, reservation or preemption for priority~\cite{themis_ftf}, critical-path heuristics for completion time.
Such rules work, but each objective then carries its own derivation and mechanism, and even a different priority weight becomes a different derivation rather than a different parameter.
What is missing is one local decision procedure in which the objective is a parameter rather than a redesign.

\phm{The dilemma: global objectives, local decisions.}
In summary, objectives are defined over whole workflows while budgets are chosen one step at a time: the critical path is unknown, the plan cannot be searched, and no single procedure enforces the different objectives.
Choosing by immediate token yield sidesteps all three only by ignoring the objective.

\section{\sys Overview}
\label{sec:sys_architecture}

\subsection{Core Idea: Working Backwards from the Objective}
\label{subsec:core_idea}

The dilemma of~\S\ref{sec:insight_challenges} binds only a controller that reasons forward, since working forward says nothing about the objective until the whole future is in hand---a future that is neither knowable (Challenge~1) nor affordable to search (Challenge~2).
\sys{} reverses the direction: it starts from the objective, asks what one more verified token is worth there, and propagates that worth back along the workflow's dependencies to the decision in front of it.
That answer is a derivative, the \emph{marginal workflow benefit} of a draft candidate: how much it shortens its workflow's completion time, net of the delay it adds to every workflow in the step, weighted by how much that workflow matters to the objective (\S\ref{sec:workflow_benefits}).

The reversal breaks the dilemma because a derivative is \emph{global in meaning}---the serving objective defines it---yet \emph{local in computation}, evaluated at the current state rather than over a future plan; it also says what may be ignored, since a quantity matters only if it can change the derivative.
Three layers follow, one per challenge:
\emph{First}, \sys{} decouples decisions across steps by reducing each step's end-to-end effect to its immediate marginal benefit along the critical path (\S\ref{sec:workflow_benefits}).
\emph{Second}, because this reduction needs only which active calls are likely critical rather than the full future DAG, \sys{} models critical-path probabilities and step state lightweightly online (\S\ref{sec:perf_modeling}).
\emph{Third}, because the objective enters only as weights on completion times, JCT, priority, and fairness become three weightings of one greedy allocator rather than three mechanisms, so stating an objective replaces designing a policy (\S\ref{sec:multi_obj_policy}).

\subsection{Architecture and Execution Flow}

\begin{figure}[t]
  \centering
  \includegraphics[width=\columnwidth]{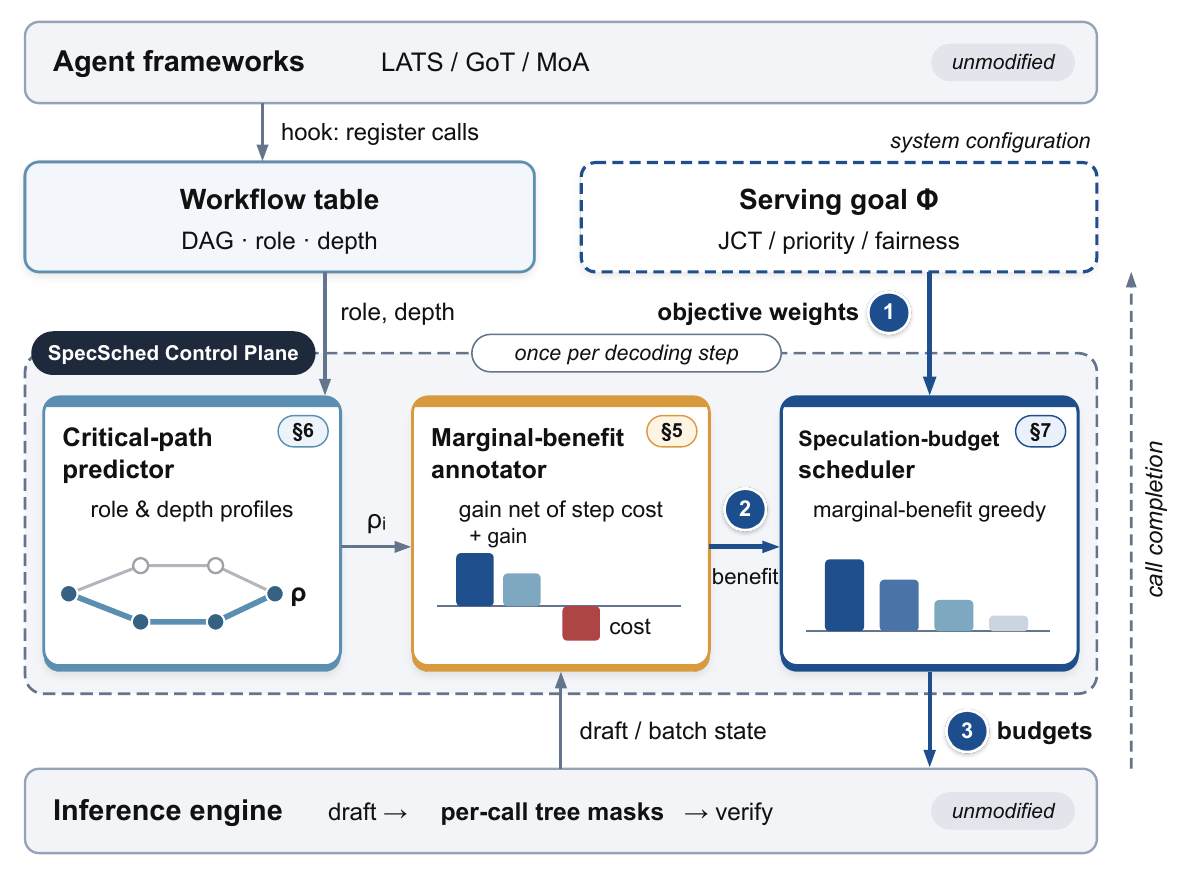}
  \vspace{-6pt}
  \caption{\sys\ sits between unmodified agent frameworks and an unmodified
  inference engine and runs once per decoding step.
  The serving objective, set by the operator rather than supplied by a
  workflow, enters \emph{first}~(1) and fixes the weight of each workflow's
  completion time; under those weights the annotator scores what one more
  verified token is worth~(2), and the scheduler turns those scores into
  per-call budgets~(3).
  Value therefore flows backwards, from the objective to the decision at hand,
  while state and completions flow forward from the engine.}
  \vspace{-12pt}
  \label{fig:overview}
  \label{fig:arch}
  \label{fig:overview_loop}
\end{figure}

\phm{One control loop per decoding step.}
Two hooks bound \sys{} (\Cref{fig:overview}): one registers each call's workflow, role, and dependencies in the \emph{workflow table}, with the \emph{serving goal} set once by the operator; one exposes the engine's draft and batch state.
Three modules run between them, once per step.
After drafting, the engine hook reports draft confidences, KV lengths, and prefill tokens, giving token gains and step latency (\Cref{eq:token_time}).
The \emph{critical-path predictor} (\S\ref{sec:perf_modeling}) turns the table's roles and depths into each active call's probability of lying on the critical path; the \emph{marginal-benefit annotator} (\S\ref{sec:workflow_benefits}) combines the two into what one more verified token is worth to its workflow, net of the latency it adds to the batch.
Expanding each draft tree from its root, the \emph{speculation-budget scheduler} (\S\ref{sec:policy}) weights those scores by the serving goal and admits a candidate only while it lowers the objective (\S\ref{sec:multi_obj_policy}), which the hook enforces through per-slot tree masks.
Verification then reveals actual progress, and a completed call releases every child whose dependencies are satisfied; the next decision starts from there.

\phm{Scope and non-goals.}
\sys leaves the engine's speculative decoding algorithm, draft model, and acceptance rule unchanged, deciding only which candidates of each active call's draft tree to verify---which is what lets operators steer verification with their existing latency, priority, and fairness objectives.

\section{Deriving Marginal Workflow Benefits}
\label{sec:workflow_benefits}
\label{sec:mechanism}

This section derives the per-step benefit that guides allocation.
It links each step's budget to the end-to-end objective, shows which part of that link matters, and reduces it to a quantity computable from three online estimates: token gains $\hat{g}_{i,t}$, step latency $\hat{\tau}_t$, and critical-path probabilities $\rho_i$, whose estimation \S\ref{sec:perf_modeling} describes.

\begin{figure}[t]
    \centering
    \includegraphics[width=0.9\linewidth]{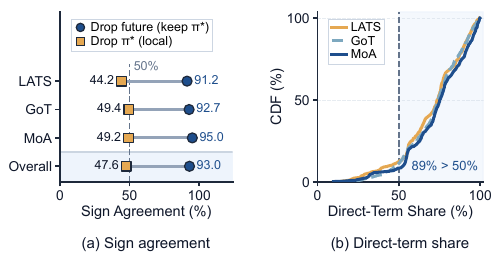}
    \vspace{-6pt}
    \caption{Validation of step-by-step decoupling across $1{,}440$ single-step perturbations on $60$ workflows (RTX~5090, exact trace replay).
(a)~Sign agreement with exact $\partial T_w / \partial x_{i,t}$: keeping $\pi^*$ while dropping future steps $R_{>t}$ predicts the right speedup/slowdown direction $93.0\%$ of the time, whereas dropping $\pi^*$ falls to $47.6\%$.
(b)~CDF of the current-step direct term's share against $R_{>t}$: it exceeds $50\%$ on $89.3\%$ of perturbations (median $74.5\%$) across LATS, GoT, and MoA, explaining why dropping $R_{>t}$ rarely flips the sign.}
    \label{fig:cp_stability}
    \vspace{-10pt}
\end{figure}

\phm{Linking a step's budget to the end-to-end objective.}
\sys{} decides only $\mathbf{x}_t$, the $t$-th column of $\mathbf{X}$, yet $\Phi$ is defined over whole workflows.
The chain rule connects the two, and it does so in the direction we need---from the objective down to this step:
\begin{equation}
  \frac{\partial \Phi}{\partial \mathbf{x}_t}
  = \sum_{w=1}^{M} \frac{\partial \Phi}{\partial T_w} \cdot \frac{\partial T_w}{\partial \mathbf{x}_t}
  = -\sum_{w=1}^{M} \frac{\partial \Phi}{\partial T_w} \cdot B_w.
  \label{eq:chain_rule_overview}
\end{equation}
Each workflow contributes two factors.
$B_w = -\partial T_w / \partial \mathbf{x}_t$ is its \emph{marginal workflow benefit}: the seconds of completion time that one more budget unit at step~$t$ saves for~$w$, a property of the workflow alone.
The weight $\partial \Phi / \partial T_w$ says how much those seconds matter, and it is the only place the serving objective appears (\S\ref{sec:multi_obj_policy}).
The rest of this section computes $B_w$.

\phm{Dropping the future-step residual.}
Differentiating~\Cref{eq:global_formulation} splits $B_w$ into what the budget does to the current step and what it does to every later one:
\begin{equation}
  \frac{\partial T_w}{\partial \mathbf{x}_t}
  = \underbrace{\frac{\partial \tau_t}{\partial \mathbf{x}_t}
    - \frac{\tau_t}{g_{i^*,t}}\,\frac{\partial g_{i^*,t}}{\partial \mathbf{x}_t}}_{\text{what it does now}}
  + \underbrace{R_{>t}}_{\text{what it does later}}.
  \label{eq:backward_guidance}
\end{equation}
Call the calls decoding at step~$t$ the \emph{active calls}; since calls along the critical path $\pi^*$ run serially by dependency, exactly one active call $i^*$ of workflow~$w$ sits on $\pi^*$.
The first term is immediate: extra budget lengthens the shared step $\tau_t$ but commits more tokens on $\pi^*$.
The residual $R_{>t}$ collects how today's budget perturbs the pace of later steps and shifts tokens between them (supplementary material derives it), and it is exactly the term no online controller can evaluate: it depends on batch compositions and decisions that have not happened.

Whether it can be discarded is an empirical question, so we measured its effect.
Across $1{,}440$ single-step perturbations replayed against exact derivatives (\Cref{fig:cp_stability}a), keeping only the current-step term predicts the direction of the change in $93.0\%$ of cases, whereas ignoring $\pi^*$ instead predicts it in $47.6\%$, below random guessing.
\Cref{fig:cp_stability}b explains why: the current-step term outweighs $R_{>t}$ in magnitude on $89.3\%$ of perturbations (median share $74.5\%$), so the residual rarely flips the sign.
End to end, an offline oracle with full lookahead improves mean JCT by $4.8\%$ over \sys{} (\S\ref{sec:eval_micro}).
The two measurements separate the two approximations: dropping $R_{>t}$ is safe, dropping $\pi^*$ is not.

\phm{Critical-path uncertainty as an expectation.}
The surviving term still names $i^*$, the active call on $\pi^*$, which is unknown while the decision is being made---and worse, $T_w$ is a maximum over paths (\Cref{eq:workflow_jct}), so it is not differentiable exactly where two branches tie, which is where a single budget unit can flip which branch is critical.
Committing to one branch would therefore make the signal jump as the leader changes.
\sys{} instead takes the expectation over $\pi^*$, weighting each active call~$i$ by its probability $\rho_i$ of lying on the critical path, $G_w(\mathbf{x}_t) = \sum_i \rho_i\,\hat{g}_{i,t}(x_{i,t})$.
Since exactly one active call of~$w$ is critical, the $\rho_i$ sum to one; near a tie, two branches receive comparable weight and budget is split rather than swinging to whichever is momentarily ahead, smoothing the hard maximum into a quantity that moves continuously with the budget.

Budgets are admitted one draft node at a time, so \sys{} evaluates the result as a finite difference rather than a derivative: for a candidate node~$u$ with acceptance probability $\hat{p}(u)$ added to active call~$i$,
\begin{equation}
  \Delta \hat{T}_w
  = \Delta \hat{\tau}_t
    - \frac{\hat{\tau}_t(\mathbf{x}_t)}{G_w(\mathbf{x}_t)}\,\Delta G_w.
  \label{eq:budget_objective}
\end{equation}
For the workflow owning call~$i$, $\Delta G_w = \rho_i \hat{p}(u)$, so $\Delta \hat{T}_w < 0$ exactly when the candidate lowers $\hat{\tau}_t / G_w$, the expected time per critical-path token; every other co-running workflow sees $\Delta G_w = 0$ and absorbs the added latency $\Delta \hat{\tau}_t$ alone.
Built from the three online estimates of~\S\ref{sec:perf_modeling}, \Cref{eq:budget_objective} is what the solver of~\S\ref{sec:multi_obj_policy} consumes.

\section{Online Performance Modeling}
\label{sec:perf_modeling}
\label{subsec:cur_step_state}
\label{subsec:cost_model}

\Cref{eq:budget_objective} needs three inputs per step: each call's token gain $\hat{g}_{i,t}$, the shared step latency $\hat{\tau}_t$, and each active call's critical-path probability $\rho_i$.
The first two follow established practice; the third is the core modeling problem.

\phm{Token gain and step latency.}
Following tree-based speculative decoding~\cite{echo,eagle2,eagle3,adaserve}, \sys{} estimates the tokens call~$i$ commits at step~$t$ from live draft confidences:
\begin{equation}
  \hat{g}_{i,t}(x_{i,t}) = 1 + \sum_{u \in S_{i,t}} \hat{p}(u),
  \label{eq:algo_gain}
\end{equation}
where $S_{i,t}$ is the selected draft subtree of size $x_{i,t}$, $\hat{p}(u)$ is node~$u$'s acceptance probability, and $1$ is the guaranteed target token.
Following prior step-latency models~\cite{adaspec,liu2025turbospec}, the shared step latency is drafting plus batched verification:
\begin{equation}
  \hat{\tau}_t(\mathbf{x}_t) = T_{\mathrm{draft}} + T_{\mathrm{verify}}(\mathbf{x}_t, \mathbf{c}_t, P),
  \label{eq:cost}
\end{equation}
with $T_{\mathrm{verify}}$ depending on the budgets $\mathbf{x}_t$, active KV lengths $\mathbf{c}_t$, and concurrent prefill tokens $P$.

\begin{figure}[t]
    \centering
    \begin{subfigure}[t]{\linewidth}
        \centering
        \includegraphics[width=\linewidth]{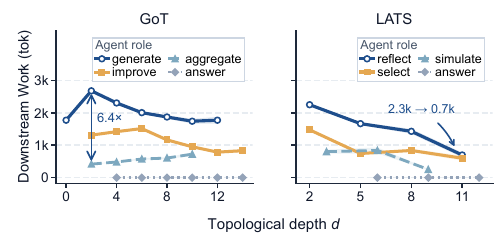}
        \vspace{-10pt}
        \subcaption{Downstream work is regular in $(r,d)$.}
        \label{fig:prob_graph_regularity}
    \end{subfigure}\\[2pt]
    \begin{subfigure}[t]{\linewidth}
        \centering
        \includegraphics[width=\linewidth]{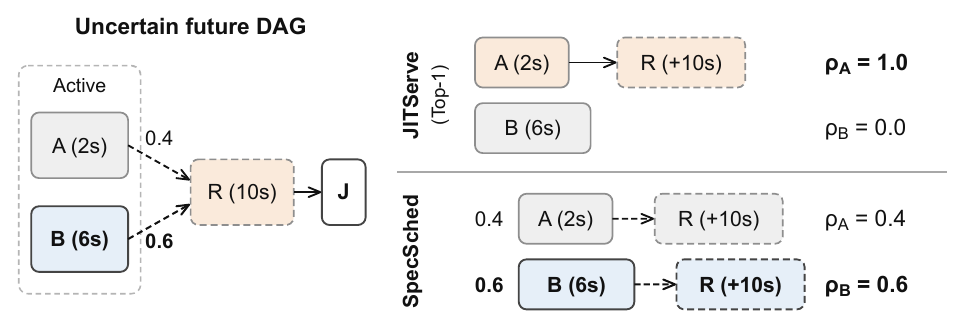}
        \vspace{-10pt}
        \subcaption{One guessed graph inverts the ranking.}
        \label{fig:prob_graph_guessing}
    \end{subfigure}
    \vspace{-6pt}
    \caption{The two signals existing predictors keep one each. (a)~Downstream critical-path work varies $6.4\times$ across roles in GoT and falls $3.2\times$ with depth in LATS---a signal Hermes ignores. (b)~An uncertain $10\text{s}$ stage~$R$ follows $A$ ($2\text{s}$) or $B$ ($6\text{s}$) with probability $0.4/0.6$; Top-1 matching, as in JITServe, attaches $R$ to~$A$ ($\rho_A{=}1.0$) and starves~$B$, whereas \sys{} keeps the $0.4/0.6$ split.}
    \label{fig:prob_graph}
    \vspace{-10pt}
\end{figure}

\phm{Critical-path probability from role and depth.}
Whether call~$i$ lies on the critical path depends on its remaining distance to the DAG sink: its unfinished output plus every downstream call not yet unfolded.
Single-call output lengths are well studied~\cite{hermes_socc,jitserve}, but the downstream graph does not exist yet, so the distance must be predicted from the observed path out of the source alone.
Two signals matter, and existing predictors retain one each.
Hermes~\cite{hermes_socc} profiles each agent role without its topological depth~$d$, missing the regularity of~\Cref{fig:prob_graph_regularity}.
JITServe~\cite{jitserve} instead commits to one Top-1 historical continuation, which in~\Cref{fig:prob_graph_guessing} attaches the uncertain stage~$R$ to~$A$ ($\rho_A{=}1.0$) and starves the true bottleneck~$B$, whereas \sys{} preserves the $0.4/0.6$ split.

\sys{} retains both signals with one empirical predictor indexed by agent role $r_i$ and depth $d_i$.
\emph{Offline}, it groups historical traces by $(r, d)$ into two sample pools: per-call output lengths and downstream work to the sink.
\emph{Online}, for each active call~$i$ with $o_i$ emitted tokens, it subtracts $o_i$ from the surviving output-length samples and adds the matched downstream-work samples, forming the remaining-work distribution $D_i$.
Comparing $\{D_j\}$ across one workflow's active calls gives each call's critical-path probability directly, $\rho_i = \Pr(D_i = \max_{j} D_j)$.

The estimate is a comparison, not a forecast, which is what keeps it cheap enough to run every step: \Cref{eq:budget_objective} uses $\rho_i$ only to rank active calls within a workflow.
Keeping both depth and distributional spread, \sys{} outperforms Hermes and JITServe by up to $1.31\times$ and $1.23\times$ (\S\ref{sec:eval_ablation}), tolerates large remaining-work errors, and degrades gracefully without history.

\section{Multi-Objective Policy Solving}
\label{sec:multi_obj_policy}
\label{sec:policy}
\label{subsec:budget_scheduler}

\sys{} supports single-workflow JCT, inter-workflow priority, and slowdown fairness with a single lightweight solver rather than a bespoke heuristic per policy, in the spirit of cluster schedulers that state policies as objectives over a common optimizer~\cite{gavel,sia}.
\Cref{tab:policy_summary} lists the three objectives and the admission rule that each induces; the rest of this section derives them.
Expressing an objective amounts to supplying its derivative with respect to workflow completion times: the estimator of \Cref{sec:perf_modeling}, the marginal-benefit computation of \Cref{sec:workflow_benefits}, and the greedy pass below are identical in all three cases.

\begin{table}[t]
\centering
\scriptsize
\setlength{\tabcolsep}{2.2pt}
\caption{Multi-objective policies unified via~\Cref{eq:global_benefit} and~\Cref{alg:greedy_budget}, where $k = \arg\max_w \hat{S}_w(\mathbf{x}_t)$ is the currently lagging workflow.}
\label{tab:policy_summary}
\vspace{-4pt}
\begin{tabular}{@{}llll@{}}
\toprule
\textbf{Policy} & \textbf{Objective $\Phi$} & \textbf{Step Selection ($\Delta \hat{\Phi}$)} & \textbf{Effect} \\
\midrule
Intra-JCT & $T_w$ & $\Delta \hat{\tau}_t - (\hat{\tau}_t / G_w)\,\Delta G_w$ & Minimizes $T_w$ \\
Priority  & $\min^{\mathrm{lex}}(T_H, T_L)$ & Pass~1: $T_H$; Pass~2: $T_L$ (spare headroom) & Cuts $S_{\mathrm{high}}$; backfills $L$ \\
Fairness  & $\max_w S_w$ & $\Delta \hat{\tau}_t - (\hat{\tau}_t / G_k)\,\Delta G_k$ & Cuts $S_{\max}$ and $\Delta S$ \\
\bottomrule
\end{tabular}
\vspace{-10pt}
\end{table}

\phm{Chain-rule weights and the greedy allocator.}
By~\Cref{eq:chain_rule_overview,eq:budget_objective}, adding one budget unit to a call in workflow~$k$ adds the shared step latency $\Delta \hat{\tau}_t$ to every active workflow but advances critical-path progress $\Delta G_k$ only for workflow~$k$.
Factoring out the positive sensitivity sum turns the chain rule into the same two-term form as~\Cref{eq:budget_objective}:
\begin{equation}
\begin{aligned}
  \Delta \hat{\Phi}
  &= \sum_{w=1}^{M} \frac{\partial \Phi}{\partial T_w}\,\Delta \hat{T}_w 
  &\propto \Delta \hat{\tau}_t
    - \frac{\partial \Phi / \partial T_k}{\sum_{w} \partial \Phi / \partial T_w}\,\frac{\hat{\tau}_t(\mathbf{x}_t)}{G_k(\mathbf{x}_t)}\,\Delta G_k.
\end{aligned}
  \label{eq:global_benefit}
\end{equation}
A candidate improves $\Phi$ whenever $\Delta \hat{\Phi} < 0$.
The objective enters only through the normalized weight $(\partial \Phi / \partial T_k)/\sum_w \partial \Phi / \partial T_w$, which rescales how much workflow~$k$'s progress counts and leaves the two-term form, its estimates, and the allocator untouched.
A different objective, or a different weighting of two workflows, changes that coefficient alone---no rule re-derived, no global problem re-solved, which is what the third challenge of \Cref{sec:insight_challenges} requires.
Because extra draft tokens eventually raise the shared step latency $\hat{\tau}_t$ while marginal gains diminish, \sys{} solves~\Cref{eq:global_benefit} with a \emph{marginal-benefit greedy} allocator (\Cref{alg:greedy_budget}).
Starting from no speculation, each iteration adds the frontier node with the most negative $\Delta \hat{\Phi}(u)$ and updates $\mathbf{x}_t^*$ whenever $\Delta \hat{\Phi}(\mathbf{x}_t^* \to \mathbf{x}_t) < 0$.
Since gains diminish, every admitted candidate clears an implicit benefit threshold, as in water-filling---except that the threshold emerges from the stopping rule rather than from a fixed budget to divide.
All three policies reuse \Cref{alg:greedy_budget} through their objective $\Phi$ (\Cref{tab:policy_summary}).

\begin{algorithm}[t]
\caption{\sys{} Greedy Budget Allocator}
\label{alg:greedy_budget}
\footnotesize
\begin{algorithmic}[1]
\Require Active calls per workflow, draft trees $\{\mathcal{T}_i\}$, serving objective $\Phi$
\Ensure Selected verification budgets $\mathbf{x}_t^* = \{x_i^*\}$
\State Initialize every active call $i$ at minimum budget ($x_i \gets 1$, root only)
\State Initialize $\hat{\tau}_t(\mathbf{x}_t)$, $\{G_w(\mathbf{x}_t)\}$, frontier $\mathcal{F}$ of $\{\mathcal{T}_i\}$, and $\mathbf{x}_t^* \gets \mathbf{x}_t$
\While{$\mathcal{F} \neq \emptyset$}
    \State For each $u \in \mathcal{F}$: compute $\Delta \hat{\Phi}(u)$ via~\Cref{eq:global_benefit}
    \State $u^* \gets \arg\min_{u \in \mathcal{F}} \Delta \hat{\Phi}(u)$
    \State Admit $u^*$ into its call's budget; update $\hat{\tau}_t(\mathbf{x}_t)$, $G_k(\mathbf{x}_t)$, and $\mathcal{F}$
    \State \textbf{if} $\Delta \hat{\Phi}(\mathbf{x}_t^* \to \mathbf{x}_t) < 0$ \textbf{then} $\mathbf{x}_t^* \gets \mathbf{x}_t$
\EndWhile
\State \Return $\mathbf{x}_t^*$
\end{algorithmic}
\end{algorithm}
\phm{Supporting intra-workflow JCT with critical-path concentration.}
\label{subsec:intra_policy}
For a single workflow, the objective is its end-to-end completion time ($\Phi = T_w$), so~\Cref{eq:global_benefit} reduces directly to~\Cref{eq:budget_objective}.
\Cref{alg:greedy_budget} then expands speculation along calls with high critical-path probability $\rho_i$ until extra step latency outweighs the expected critical-path time saved, concentrating budget on the bottleneck branch.

\label{subsec:inter_policy}

When multiple workflows share a GPU batch,~\Cref{eq:global_benefit} keeps the same two-term structure and coordinates budgets across workflows solely through the serving objective $\Phi$.
Both objectives below are stated over \emph{slowdown}~\cite{themis}, how many times slower a workflow finishes under sharing than when running alone:
\begin{equation}
  S_w = \frac{T_w}{T_w^{\mathrm{solo}}},
  \label{eq:slowdown_def}
\end{equation}
where $T_w^{\mathrm{solo}}$ is workflow~$w$'s solo completion time, and a slowdown of one means zero interference.

\phm{Supporting inter-workflow priority with two-pass allocation.}
\label{subsubsec:priority}
With a high-priority workflow $H$ and a lower-priority workflow $L$ (extending directly to multiple tiers), \sys{} formalizes strict priority as the lexicographic objective $\min^{\mathrm{lex}}(T_H, T_L)$: minimize $T_H$ first, and then minimize $T_L$ without degrading $T_H$.

\sys{} solves $\min^{\mathrm{lex}}(T_H, T_L)$ with two passes of \Cref{alg:greedy_budget}: Pass~1 optimizes $T_H$ ($\partial\Phi/\partial T_H = 1$, $\partial\Phi/\partial T_L = 0$ in~\Cref{eq:global_benefit}), and Pass~2 freezes $H$'s allocation to run \Cref{alg:greedy_budget} for $L$ ($\partial\Phi/\partial T_L = 1$) over any remaining unused verification headroom (\S\ref{sec:implementation}).

Unlike workflow-agnostic priority, which inflates budgets across every call of $H$, weighting candidates by $\rho_i$ concentrates Pass~1 on $H$'s critical path and avoids stretching shared steps for off-critical branches that cannot advance $H$'s next join (the failure mode in~\S\ref{subsec:motivation_exploration}).
Together with opportunistic backfilling for $L$ in Pass~2, this delivers the lowest $S_{\mathrm{high}}$ while reducing makespan as a by-product (\S\ref{sec:eval_e2e}).

\phm{Supporting inter-workflow fairness with lag-directed allocation.}
\label{subsubsec:fairness}
Following finish-time fairness~\cite{themis_ftf}, \sys{} minimizes the \emph{maximum slowdown} $S_{\max}$ across $M$ concurrent workflows, bounding worst-case interference and narrowing the slowdown gap $\Delta S = \max_w S_w - \min_w S_w$ ($\Delta S = 0$ means exact fairness):
\begin{equation}
  \Phi
  = S_{\max}
  = \max_{w} S_w
  = \max_{w} \frac{T_w}{T_w^{\mathrm{solo}}}.
  \label{eq:fair_obj}
\end{equation}

Differentiating Eq.~\eqref{eq:fair_obj} at the currently worst-off workflow $k = \arg\max_w \hat{S}_w(\mathbf{x}_t)$ gives $\partial\Phi/\partial T_k = 1/\hat{T}_k^{\mathrm{solo}}$ and $\partial\Phi/\partial T_w = 0$ for $w \neq k$.
Substituting these weights into~\Cref{eq:global_benefit} cancels $1/\hat{T}_k^{\mathrm{solo}}$, yielding
\begin{equation}
  \Delta \hat{\Phi}
  \propto \Delta \hat{\tau}_t - \frac{\hat{\tau}_t(\mathbf{x}_t)}{G_k(\mathbf{x}_t)}\,\Delta G_k.
  \label{eq:fair_benefit}
\end{equation}
\sys{} projects $\hat{S}_w(\mathbf{x}_t) = \hat{T}_w(\mathbf{x}_t)/\hat{T}_w^{\mathrm{solo}}$ online from elapsed time, remaining work (\S\ref{sec:perf_modeling}), and solo pace via Eq.~\eqref{eq:cost} without peers.
Shared delay applies only over the co-running overlap, while any longer tail runs at solo pace (supplementary material).
At each iteration of \Cref{alg:greedy_budget}, \sys{} directs the next candidate to whichever workflow currently lags most, automatically alternating among peers and updating $\mathbf{x}_t^*$ whenever the net change reduces $\max_w \hat{S}_w(\mathbf{x}_t)$.
\sys{} thus equalizes end-to-end slowdown across workflows, whereas workflow-agnostic fairness balances only step throughput.

\section{Implementation}
\label{sec:implementation}
\label{sec:impl}

We implement \sys in ${\sim}4.5\text{K}$ lines of C++ and Python atop \texttt{llama.cpp}~\cite{llamacpp}, exposing an OpenAI-compatible API.
Parts of the system and experiments were implemented with the assistance of AI coding agents.

\phm{Engine requirements.}
\sys requires only per-step access to each call's decoding state and batched verification of per-call draft-tree sizes.
Any continuous-batching engine with tree speculation provides both; vLLM~\cite{vllm} and SGLang~\cite{sglang}, for instance, need only per-call tree-attention masks in place of their batch-uniform tree shape.
We adopt \texttt{llama.cpp} because it targets quantized on-device inference and natively supports per-call tree sizes.

\phm{Slot descriptor.}
\texttt{llama.cpp} runs each call in a \emph{slot} that holds its KV cache and decoding state.
After drafting, the engine-side hook exposes one \emph{slot descriptor} per active call without tensor copies (\Cref{fig:impl_api}, top): its KV length, emitted tokens, concurrent prefill tokens, and draft tree, which together with $r_i$ and $d_i$ from the workflow table determine $\hat{g}_{i,t}$, $\hat{\tau}_t$, and $\rho_i$ (\S\ref{sec:perf_modeling}).
Once \Cref{alg:greedy_budget} returns, \texttt{set\_verify\_budget()} prunes each draft tree to its selected subtree $S_{i,t}$ and builds its tree-attention mask; strict priority's Pass~2 (\S\ref{subsubsec:priority}) uses the node capacity left after Pass~1.

\phm{Call registration.}
Agent frameworks declare structure rather than budgets: a framework-side hook tags each request with its \texttt{workflow}, \texttt{role}, and \texttt{parents} (\Cref{fig:impl_api}, bottom), which \sys records in the workflow table to dispatch each call once its parents complete.
The serving goal $\Phi$ is not part of any request; the operator sets it once as a system configuration.
The hook takes fewer than $20$ lines of code in LATS~\cite{lats}, GoT~\cite{got}, and MoA~\cite{moa}, leaving their agent logic unmodified.
The critical-path predictor recomputes $\rho_i$ asynchronously on background threads, off the decoding path.

\begin{figure}[t]
\begin{lstlisting}[basicstyle=\ttfamily\footnotesize,
  columns=fullflexible,keepspaces=true,frame=tb,
  xleftmargin=2pt,mathescape=true,
  commentstyle=\itshape,morecomment={[l]{//}}]
struct SlotDesc { CallId call;
  int kv_len, emitted;   // $c_i$, $o_i$
  int prefill_tokens;    // aggregated into $P$
  DraftTree* tree; };    // $\mathcal{T}_i$ with $\hat{p}(u)$
span<const SlotDesc> observe_slots();
void set_verify_budget(SlotId i, NodeSet S); // $S_{i,t}$
{ "prompt": ..., "workflow": "w3",
  "role": "evaluate", "parents": ["c4","c7"] }
\end{lstlisting}
\vspace{-6pt}
\caption{\sys's two hooks: slot descriptor (top) and call registration (bottom).}
\label{fig:impl_api}
\vspace{-10pt}
\end{figure}

\section{Evaluation}
\label{sec:eval}
\label{sec:evaluation}

\begin{figure*}[t]
    \centering
    \includegraphics{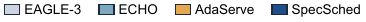}\\[1pt]
    \begin{subfigure}[t]{0.245\textwidth}
        \centering
        \includegraphics[width=\linewidth]{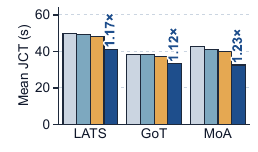}
        \caption{RTX~5090: mean.}
        \label{fig:e2e_mean}
    \end{subfigure}\hfill
    \begin{subfigure}[t]{0.245\textwidth}
        \centering
        \includegraphics[width=\linewidth]{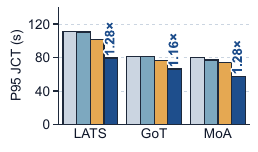}
        \caption{RTX~5090: P95.}
        \label{fig:e2e_p95}
    \end{subfigure}\hfill
    \begin{subfigure}[t]{0.245\textwidth}
        \centering
        \includegraphics[width=\linewidth]{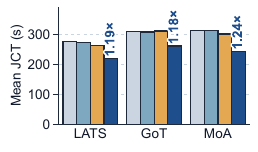}
        \caption{DGX Spark: mean.}
        \label{fig:e2e_mean_32b}
    \end{subfigure}\hfill
    \begin{subfigure}[t]{0.245\textwidth}
        \centering
        \includegraphics[width=\linewidth]{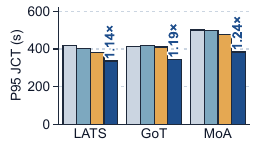}
        \caption{DGX Spark: P95.}
        \label{fig:e2e_p95_32b}
    \end{subfigure}
    \vspace{-8pt}
    \caption{Single-workflow mean and P95 JCT on RTX~5090 (Qwen3-14B) and DGX Spark (Gemma4-31B); labels show \sys's speedup over the best baseline of each group.}
    \label{fig:e2e_jct}
    \vspace{-13pt}
\end{figure*}

\begin{figure*}[t]
    \centering
    \begin{subfigure}[t]{0.245\textwidth}
        \centering
        \includegraphics[width=\linewidth]{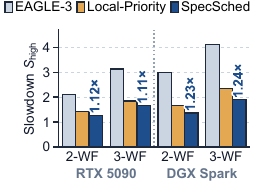}
        \caption{Priority: $S_{\mathrm{high}}$.}
        \label{fig:inter_prio_shigh}
    \end{subfigure}\hfill
    \begin{subfigure}[t]{0.245\textwidth}
        \centering
        \includegraphics[width=\linewidth]{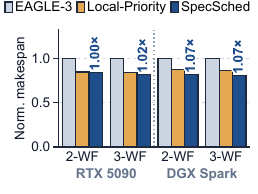}
        \caption{Priority: makespan.}
        \label{fig:inter_prio_mksp}
    \end{subfigure}\hfill
    \begin{subfigure}[t]{0.245\textwidth}
        \centering
        \includegraphics[width=\linewidth]{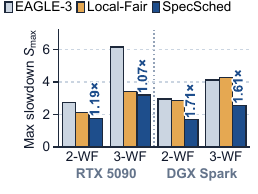}
        \caption{Fairness: $S_{\max}$.}
        \label{fig:inter_fair_smax}
    \end{subfigure}\hfill
    \begin{subfigure}[t]{0.245\textwidth}
        \centering
        \includegraphics[width=\linewidth]{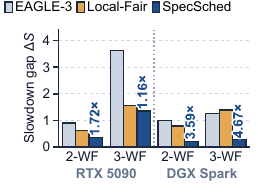}
        \caption{Fairness: $\Delta S$.}
        \label{fig:inter_fair_gap}
    \end{subfigure}
    \vspace{-8pt}
    \caption{Multi-workflow (a, b) priority and (c, d) fairness with two (2-WF) and three (3-WF) co-running workflows on RTX~5090 and DGX Spark; makespan is normalized to EAGLE-3; labels show the best baseline's value in each group divided by \sys's (higher favors \sys).}
    \label{fig:eval_inter}
    \vspace{-13pt}
\end{figure*}

We evaluate \sys on three agentic workflows over three benchmarks on two on-device GPUs, and find that solving for the objective backwards pays off on every axis we measured: end-to-end JCT, priority, and fairness (\S\ref{sec:eval_e2e}), the cost of its two approximations (\S\ref{sec:eval_micro}), its behavior across regimes (\S\ref{sec:eval_sensitivity}), and its overhead (\S\ref{sec:eval_overhead}).
Across both GPUs, \sys speeds up overall mean JCT by $1.22\times$--$1.24\times$ and P95 JCT by $1.26\times$--$1.36\times$ over EAGLE-3; with two or three co-running workflows, it cuts high-priority slowdown by $39.3\%$--$54.0\%$ and the slowdown gap by $60.0\%$--$78.6\%$.
It trails a hindsight-optimal DP Oracle by only $4.8\%$ on RTX~5090 and adds at most $0.57$\,ms of CPU overhead per step on either GPU.

\subsection{Experimental Setup}
\label{sec:eval_setup}
\phm{Hardware and models.}
We evaluate on two on-device platforms: an NVIDIA RTX~5090 ($32$\,GB GDDR7, Xeon 8470Q host) serving 6-bit Qwen3-14B, and an NVIDIA DGX Spark~\cite{nvidia_dgx_spark} ($128$\,GB unified LPDDR5X, 20-core ARM) serving 4-bit Gemma4-31B.
A Spark step is an order of magnitude longer than a 5090 step, so the same control decision is worth more there.

\phm{Workloads.}
We run LATS~\cite{lats}, GoT~\cite{got}, and MoA~\cite{moa} (\S\ref{sec:research_background})---tree search, asymmetric multi-join graphs, and wide fan-outs---on HotpotQA~\cite{hotpotqa}, FinQA~\cite{finqa}, and GovReport~\cite{govreport}, splitting each workload's traces once into disjoint profiling and held-out sets at $1{:}3$.
Single-workflow runs submit calls closed-loop as dependencies resolve; multi-workflow runs co-locate two or three workflows of equal or unequal length.
Unless noted, each result aggregates all three benchmarks.

\phm{Baselines.}
Three single-workflow baselines run on the same \texttt{llama.cpp} EAGLE-3 engine: (1)~\emph{EAGLE-3}~\cite{eagle3}, static per-call draft trees; (2)~\emph{ECHO}~\cite{echo}, confidence-pruned dynamic trees; (3)~\emph{AdaServe}~\cite{adaserve}, a shared step budget across calls.
For multiple workflows we add (4)~\emph{Local-Priority} and (5)~\emph{Local-Fair}, which pursue \sys's objective $\Phi$ but score candidates by local step throughput---the closest to a workflow-aware baseline that prior budget control supports.
All baselines are tuned offline per GPU; \sys selects only the sample count $Q$ (\S\ref{sec:eval_sensitivity}).\footnote{ECHO and AdaServe are the state of the art for per-call tree shaping and cross-call budget sharing, respectively. Other budget-control works~\cite{opttree,adaspec,tetris,goodspeed} likewise ignore workflow dependencies, and drafting methods~\cite{medusa,sequoia} are orthogonal. Tuning details are in the supplementary material.}

\phm{Metrics.}
One metric per objective of \S\ref{sec:multi_obj_policy}, plus a guard that it was not met at another's expense: mean and P95 JCT for latency (the overall P95 pools all jobs); the high-priority slowdown $S_{\mathrm{high}}$ guarded by makespan; and $S_{\max}=\max_w S_w$ guarded by $\Delta S = \max_w S_w - \min_w S_w$, which is $0$ under exact fairness.
All JCT numbers are end-to-end wall-clock, so they include the control-plane stages on the decoding path (\S\ref{sec:eval_overhead}).

\subsection{End-to-End Performance}
\label{sec:eval_e2e}

\phm{Intra-workflow coordination.}
Workflow-aware budgets shorten single-workflow JCT on every workload and both GPUs (\Cref{fig:e2e_jct}): $1.22\times$--$1.24\times$ in the mean over static EAGLE-3, $1.17\times$--$1.23\times$ over the dynamic baselines ECHO and AdaServe.
The margin survives the strictest reading: against the \emph{best} baseline in each group, workload by workload, \sys still gains $1.12\times$--$1.24\times$ in mean and $1.14\times$--$1.28\times$ in P95 JCT, the largest on wide-fan-out MoA.
Neither dynamic baseline lacks adaptivity---both reshape draft trees every step---but both allocate without knowing which calls lie on the critical path, spending budget on branches that cannot advance the next join (\S\ref{sec:motivation}).
The tail improves more than the mean ($1.26\times$ and $1.36\times$ in P95): a workflow lands in the tail when it is long and branchy, exactly when a static per-call budget is furthest from what a global objective would choose.

\phm{Inter-workflow priority.}
Priority is met without paying for it in makespan (\Cref{fig:inter_prio_shigh,fig:inter_prio_mksp}).
\sys cuts the high-priority workflow's slowdown by $39\%$ (RTX~5090) to $54\%$ (DGX Spark) over EAGLE-3 and $10\%$--$19\%$ over Local-Priority, while \emph{shortening} makespan ($16\%$--$19\%$ against EAGLE-3, never worse than Local-Priority).
The two usually trade off, since protecting one workflow idles the others; here they do not, because \sys concentrates $H$'s budget on its critical path rather than inflating every call, leaving headroom for Pass~2 to backfill with $L$'s drafts (\S\ref{subsubsec:priority}).

\begin{figure*}[t]
    \centering
    \includegraphics{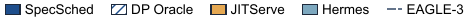}\\[1pt]
    \begin{subfigure}[t]{0.245\textwidth}
        \centering
        \includegraphics[width=\linewidth]{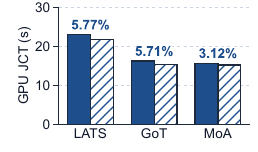}
        \caption{Dropping future terms.}
        \label{fig:opt_jct}
    \end{subfigure}\hfill
    \begin{subfigure}[t]{0.245\textwidth}
        \centering
        \includegraphics[width=\linewidth]{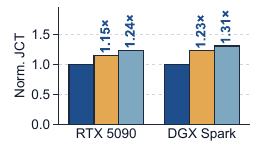}
        \caption{Critical-path predictors.}
        \label{fig:mech_intra}
    \end{subfigure}\hfill
    \begin{subfigure}[t]{0.245\textwidth}
        \centering
        \includegraphics[width=\linewidth]{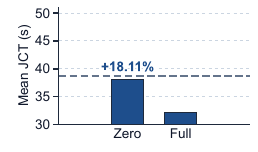}
        \caption{Profiling history.}
        \label{fig:cp_cold}
    \end{subfigure}\hfill
    \begin{subfigure}[t]{0.245\textwidth}
        \centering
        \includegraphics[width=\linewidth]{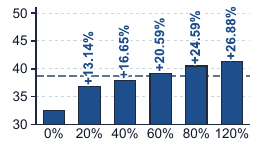}
        \caption{Prediction noise.}
        \label{fig:cp_noise}
    \end{subfigure}
    \vspace{-8pt}
    \caption{Microbenchmarks on RTX~5090 ((b) also on DGX Spark): (a)~GPU JCT vs.\ an offline DP Oracle (labels: oracle's JCT reduction relative to \sys); (b)~mean JCT normalized to native \sys{} ($=1$) with its $\rho_i$ estimator replaced (labels: \sys's speedup); (c, d)~\sys's mean JCT without profiling history and under additive Gaussian prediction error with standard deviation $\sigma$ (\% of mean remaining work) (labels: JCT increase over each panel's full-history, error-free run).}
    \label{fig:eval_micro}
    \label{fig:eval_optimality}
    \label{fig:cp_robust}
    \vspace{-13pt}
\end{figure*}

\begin{figure*}[t]
    \centering
    \begin{subfigure}[t]{0.245\textwidth}
        \centering
        \includegraphics[width=\linewidth]{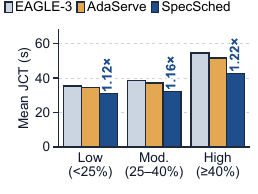}
        \caption{Intra-workflow complexity.}
        \label{fig:sens_conc}
    \end{subfigure}\hfill
    \begin{subfigure}[t]{0.245\textwidth}
        \centering
        \includegraphics[width=\linewidth]{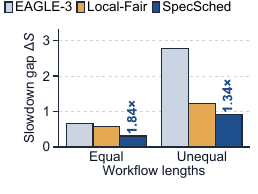}
        \caption{Fairness heterogeneity.}
        \label{fig:sens_fair}
    \end{subfigure}\hfill
    \begin{subfigure}[t]{0.245\textwidth}
        \centering
        \includegraphics[width=\linewidth]{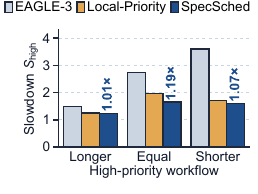}
        \caption{Priority heterogeneity.}
        \label{fig:sens_prio}
    \end{subfigure}\hfill
    \begin{subfigure}[t]{0.245\textwidth}
        \centering
        \includegraphics[width=\linewidth]{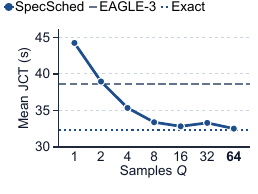}
        \caption{Critical-path samples $Q$.}
        \label{fig:sens_q}
    \end{subfigure}
    \vspace{-8pt}
    \caption{Sensitivity on RTX~5090 to (a)~intra-workflow concurrency complexity (share of steps with ${\ge}4$ active calls), (b, c)~length heterogeneity of fairness ($\Delta S$) and priority ($S_{\mathrm{high}}$) mixes, and (d)~the number of samples $Q$ in critical-path (CP) estimation on the six HotpotQA workflows of \Cref{fig:cp_cold,fig:cp_noise} (dotted: exact evaluation of $\rho_i$; default $Q$ in bold); labels in (a--c) show the best baseline's value in each group divided by \sys's, i.e., \sys's speedup in~(a) and the factor by which it reduces $\Delta S$ in~(b) and $S_{\mathrm{high}}$ in~(c) relative to that baseline.}
    \label{fig:eval_sens}
    \vspace{-13pt}
\end{figure*}

\phm{Inter-workflow fairness.}
Among equal-priority peers, \sys narrows the slowdown gap by $60\%$ (RTX~5090) to $79\%$ (DGX Spark) over EAGLE-3 and bounds the worst-off workflow $36\%$--$48\%$ tighter, beating Local-Fair on both metrics and GPUs (\Cref{fig:inter_fair_smax,fig:inter_fair_gap}).
Local-Fair does not even beat EAGLE-3 reliably---with three workflows on DGX Spark it leaves a wider gap---which is \S\ref{sec:motivation}'s point at its sharpest: equalizing step throughput is a different objective, not a conservative approximation of fairness.
Weighting by workflow-level progress instead (Eq.~\eqref{eq:fair_benefit}) steers budget to whichever workflow is furthest behind on its own schedule (\S\ref{subsubsec:fairness}), which is why \sys's lead grows with concurrency.

\subsection{Microbenchmarks}

\label{sec:eval_micro}
\label{sec:eval_mechanism}
\label{sec:eval_ablation}
\label{sec:eval_optimality}

\sys makes two approximations: it drops future-step terms and estimates $\rho_i$ rather than computing it.
This subsection measures what each costs, and how far the second degrades before \sys stops helping.

\phm{Impact of dropping future terms.}
\Cref{fig:opt_jct} replays $10$ completed RTX~5090 workflows against an offline \emph{DP Oracle} that, given full hindsight of topology, output lengths, acceptance rates, and batch compositions, solves backward dynamic programming over the state space.
\sys reaches $18.1$\,s mean GPU JCT against the oracle's $17.22$\,s---only $4.8\%$ apart, $3.1\%$ on MoA to $5.8\%$ on LATS.
The oracle is a bound, not an alternative: even offline with search accelerations it needs $19.8$\,s per trace, against $0.028$\,s of allocation time for \sys.
Dropping the future-step terms therefore costs $3.1\%$--$5.8\%$ of GPU JCT and buys a solver needing neither hindsight nor a search over future steps.

\phm{Critical-path prediction.}
\Cref{fig:mech_intra} swaps only the $\rho_i$ estimator for \emph{JITServe}'s and \emph{Hermes}'s, keeping \sys's latency model and solver; since neither targets speculative decoding, we port them as remaining-work estimators with the limitations analyzed in \S\ref{sec:perf_modeling}.
\sys beats both on both platforms---$1.15\times$ over JITServe and $1.24\times$ over Hermes on RTX~5090, $1.23\times$ and $1.31\times$ on DGX~Spark---because it keeps the full critical-path distribution where JITServe guesses one graph and Hermes cannot see downstream work.

\phm{Predictor robustness.}
We test two ways the predictor can fail (\Cref{fig:cp_cold,fig:cp_noise}).
Without profiling history, \sys weights all calls equally and performs like EAGLE-3 (within $1.5\%$).
With a wrong estimate---Gaussian error of standard deviation $\sigma$ on each call's remaining work---it still beats EAGLE-3 at $\sigma \le 40\%$ but runs $1.5\%$--$6.8\%$ slower at $\sigma \ge 60\%$.
A wrong estimate is thus worse than none: it actively moves budget to off-critical calls, where no estimate merely disables the preference.
The loss saturates beyond $\sigma{=}80\%$ ($+24.6\%$ vs.\ $+26.9\%$ at $120\%$), once the ranking is uncorrelated with the truth.

\subsection{Sensitivity Analysis}
\label{sec:eval_sensitivity}

The results above aggregate all workloads; this subsection asks where the gain comes from, grouping runs by workflow concurrency, by how unequal co-running workflows are, and by the estimator's sample count.

\phm{Intra-workflow complexity.}
The gain grows with the amount of intra-workflow concurrency, from $1.15\times$ to $1.28\times$ over EAGLE-3 as workflows move from low to high complexity (\Cref{fig:sens_conc}; complexity is the share of decoding steps with at least four active calls, binned at $25\%$ and $40\%$).
The trend is the mechanism's own: wider parallel stages mean more branches competing in one step and a sharper asymmetry between them, which is precisely the gap between a per-call budget and a globally allocated one.
\sys never loses in the low-complexity bin either, so the coordination is not a bet that pays off only on hard inputs.

\phm{Inter-workflow heterogeneity.}
To test uneven workflow durations, \Cref{fig:sens_fair,fig:sens_prio} group RTX~5090 mixes by length ratio: fairness mixes have equal or unequal workflow lengths, and priority mixes have a high-priority workflow longer than, equal to, or shorter than the others.
This is the harder regime, because slowdown is a ratio: the same shared delay costs a short workflow more than a long one.
With unequal lengths \sys holds $\Delta S$ at $0.91$, cutting it $67\%$ below EAGLE-3 and $25\%$ below Local-Fair; with a short high-priority workflow---the hardest case---it caps $S_{\mathrm{high}}$ at $1.60\times$, $7\%$ ahead of Local-Priority.
DGX Spark (not plotted) follows with larger margins ($85\%$ and $80\%$ on $\Delta S$)---an effect a per-step view cannot see, since it measures tokens rather than fractions of a workflow.

\phm{Critical-path samples.}
Sampling $\rho_i$ needs few samples and costs nothing to over-provision (\Cref{fig:sens_q}; $Q$ is the samples per active call).
One or two are worse than not coordinating at all---a single draw turns the distribution back into a guess, the failure mode of \Cref{fig:prob_graph_guessing}---but $Q{=}8$ recovers the full gain and the default $Q{=}64$ lands within $0.46\%$ of evaluating $\rho_i$ exactly.
Over-provisioning is free because CP estimation stays at $8.4$--$12.1\,\mu$s per step across the sweep.

\subsection{Control-Plane Overhead}
\label{sec:eval_overhead}

\begin{figure}[t]
    \centering
    \includegraphics{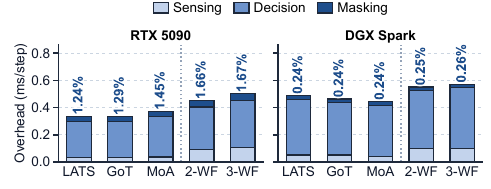}
    \vspace{-8pt}
    \caption{Per-step control-plane CPU overhead breakdown inside \texttt{llama.cpp} on RTX~5090 and DGX Spark across single-workflow and multi-workflow (2-WF, 3-WF) scenarios; labels show total overhead as a share of GPU step time.}
    \label{fig:eval_overhead}
    \vspace{-13pt}
\end{figure}

Unified control costs at most $0.57$\,ms of CPU time per step on either GPU---$1.2\%$--$1.7\%$ of an RTX~5090 step and $0.24\%$--$0.26\%$ of a DGX Spark step---and every JCT reported above is measured with that cost paid (\Cref{fig:eval_overhead}).
Of the three stages---\emph{sensing}, \emph{decision}, \emph{masking}---decision dominates ($0.26$--$0.45$\,ms), the expected shape: it alone must run between drafting and verification, while recomputing $\rho_i$ overlaps decoding on a background thread.
The total stays small because one greedy pass replaces a search: the allocator touches each frontier node at most once per step, in-process on metadata the engine already holds.

\section{Related Work and Discussions}
\label{sec:related}

\phm{Speculative decoding for LLMs and agents.}
Prior work accelerates speculative decoding~\cite{leviathan2023fast,chen2023speculative} through tree verification~\cite{specinfer,sequoia}, retrieval drafting~\cite{rest_naacl24,lookahead}, early exiting~\cite{kangaroo_neurips24,layerskip_acl24}, and distillation~\cite{distillspec_iclr24,onlinespec_icml24}, adapting tree shape from per-call confidence~\cite{eagle2,eagle3,opttree,pearl}, SLOs~\cite{adaserve}, or batch-level cost models~\cite{adaspec,echo,tetris,goodspeed}.
AgentSpec~\cite{agentspec_emnlp26} and EdgeAgent~\cite{edgeagent} adapt budgets without modeling concurrent DAG dependencies.
\sys instead assigns per-step budgets across dependent calls by their marginal effect on workflow completion time.

\phm{Scheduling for emerging LLM applications.}
Agentic applications compose calls via multi-agent collaboration~\cite{autogen,metagpt}, tool use~\cite{react,toolformer_neurips23}, and tree or graph reasoning~\cite{tot,lats,got}; existing schedulers~\cite{parrot,agentix,ayo,llmsched,hermes_socc,justitia} focus on routing queues and stages across cloud workers rather than per-step speculation budgets.
JITServe~\cite{jitserve} predicts stage deadlines from the single closest historical graph, whereas \sys{} retains a remaining-work distribution so uncertain futures do not invert branch rankings before a join.
Systems for KV-cache reuse and memory management under standard decoding~\cite{sglang,cachedattention_atc24,infercept_icml24,pie_sosp25} are orthogonal.

On edge devices, activation sparsity~\cite{powerinfer,dejavu_icml23}, flash offloading~\cite{flexgen,llminflash_acl24}, and quantization~\cite{gptq_iclr23,awq_mlsys24} shrink footprints beneath \sys's control plane, and Agent.xpu~\cite{agentxpu} schedules agents across a heterogeneous SoC.

\phm{Limitations and Discussion.}
Three regimes remain future work: modeling remaining work in tokens alone lets slow tool calls shift the critical path; open-ended agents lack regular $(r_i,d_i)$ buckets, where \sys{} falls back to workflow-unaware allocation. It is promising to apply DAG-aware speculation to cloud serving that targets end-to-end workflow performance.

\section{Conclusion}
\label{sec:conclusion}

\sys{} recasts verification-budget control as global workflow coordination: it scores candidates by marginal workflow benefit using role- and depth-indexed critical-path probabilities and chain-rule objective weights, letting one greedy allocator serve JCT, priority, and fairness.
On two on-device GPUs, \sys{} speeds up mean JCT by $1.22\times$--$1.24\times$ over EAGLE-3, trails a hindsight-optimal schedule by 4.8\%, and cuts high-priority and worst-case slowdowns by up to 54\% and 48\%.

\bibliographystyle{plain}
\bibliography{main}

\clearpage
\appendix
\numberwithin{equation}{section}
\setcounter{figure}{0}
\setcounter{table}{0}
\renewcommand{\theequation}{\thesection.\arabic{equation}}
\renewcommand{\thefigure}{A\arabic{figure}}
\renewcommand{\thetable}{A\arabic{table}}
\setlength{\dbltextfloatsep}{6pt plus 2pt minus 2pt}
\setlength{\belowcaptionskip}{2pt}
\setlength{\abovedisplayskip}{4pt plus 1pt minus 1pt}
\setlength{\belowdisplayskip}{4pt plus 1pt minus 1pt}

\section{Derivation of Marginal Completion-Time Sensitivity (\S5, Eq.~(5))}
\label{app:partial_deriv}

Recall Eqs.~(2)--(3) (\S3.2): for workflow $w$ with root-to-sink path set $\Pi_w$,
\begin{equation}
\begin{aligned}
  T_w(\mathbf{X}) &= \max_{\pi \in \Pi_w} L_\pi(\mathbf{X}), \\
  L_\pi(\mathbf{X}) &= \sum_{u \in \pi} t_u(\mathbf{X}),
  \qquad
  t_u = \frac{\tau_s(\mathbf{x}_s)}{g_{i,s}(x_{i,s})}.
\end{aligned}
  \label{eq:s_formulation}
\end{equation}
Across steps, $\tau_s = \tau_s(\mathbf{x}_s; h_s)$ and $g_{i,s} = g_{i,s}(x_{i,s}; h_s)$ depend on prior allocations via the execution state $h_s = h_s(\mathbf{X}_{<s})$ (call progress, KV lengths, batch membership), so steps $s < t$ are independent of $\mathbf{x}_t$ (causality) while $s > t$ may vary; below, $\partial / \partial \mathbf{x}_t$ denotes the total derivative through $h_s$ with $\mathbf{x}_s$ ($s \neq t$) fixed.

Let $\pi^* \in \arg\max_{\pi \in \Pi_w} L_\pi(\mathbf{X})$ be the critical path and $\mathcal{S}(\pi^*)$ the set of decoding steps at which $\pi^*$ has an active call.
Because dependencies serialize calls along a DAG path, one active call $i^* \in \pi^*$ decodes at each step $s \in \mathcal{S}(\pi^*)$, committing $g_{i^*,s}$ tokens at amortized time $t_s = \tau_s / g_{i^*,s}$.

\begin{proposition}[Main Paper Eq.~(5)]
\label{prop:eq5}
Assume deterministic (or coupled) lossless verification so that $\Pi_w$, total emitted tokens $N_{\pi^*} = \sum_{s \in \mathcal{S}(\pi^*)} g_{i^*,s}$ along $\pi^*$, and prompt prefill are invariant to $\mathbf{x}_t$; a locally unique critical path $\pi^*$; and a differentiable fluid relaxation of later steps $s > t$ in which $\mathcal{S}(\pi^*)$ is fixed, $g_{i^*,s} > 0$, and the tail step may commit fractional tokens at pace $t_s$ so $\tau_s = g_{i^*,s}\,t_s$.
Then for any step $t \in \mathcal{S}(\pi^*)$,
\begin{equation}
\begin{aligned}
  \frac{\partial T_w(\mathbf{X})}{\partial \mathbf{x}_t}
  &= \underbrace{\frac{\partial \tau_t}{\partial \mathbf{x}_t}
       - \frac{\tau_t}{g_{i^*,t}}\,\frac{\partial g_{i^*,t}}{\partial \mathbf{x}_t}}_{\text{direct (step } t \text{ on } \pi^*\text{)}} \\
  &\quad + \underbrace{\sum_{s > t}\!\left(
        g_{i^*,s}\,\frac{\partial t_s}{\partial \mathbf{x}_t}
        + (t_s - t_t)\,\frac{\partial g_{i^*,s}}{\partial \mathbf{x}_t}
      \right)}_{R_{>t},\;\text{indirect (future)}},
\end{aligned}
  \label{eq:s_eq5}
\end{equation}
where sums over $s$ run over $\mathcal{S}(\pi^*)$.
\end{proposition}

\begin{proof}
\textbf{Step 1 (Envelope theorem and step grouping).}
By Danskin's envelope theorem at the locally unique maximizer $\pi^*$, $\partial T_w / \partial \mathbf{x}_t = \partial L_{\pi^*} / \partial \mathbf{x}_t$.
Grouping tokens $u \in \pi^*$ by commit step $s \in \mathcal{S}(\pi^*)$---with $g_{i^*,s} t_s = \tau_s$---and omitting $\mathbf{x}_t$-invariant prompt prefill gives
\begin{equation}
  L_{\pi^*}(\mathbf{X})
  = \sum_{s < t} \tau_s + \tau_t(\mathbf{x}_t) + \sum_{s > t} g_{i^*,s}\,t_s.
  \label{eq:s_L_split}
\end{equation}

\textbf{Step 2 (Differentiation and token conservation).}
Past steps ($s < t$) are independent of $\mathbf{x}_t$ by causality, so differentiating Eq.~\eqref{eq:s_L_split} yields
\begin{equation}
  \frac{\partial T_w}{\partial \mathbf{x}_t}
  = \frac{\partial \tau_t}{\partial \mathbf{x}_t}
    + \sum_{s > t}\!\left(
        g_{i^*,s}\,\frac{\partial t_s}{\partial \mathbf{x}_t}
        + t_s\,\frac{\partial g_{i^*,s}}{\partial \mathbf{x}_t}
      \right).
  \label{eq:s_diff}
\end{equation}
Meanwhile, lossless verification fixes $\sum_{s} g_{i^*,s} = N_{\pi^*}$; differentiating with respect to $\mathbf{x}_t$ (with $s < t$ fixed) gives the conservation identity $\sum_{s > t} \partial g_{i^*,s}/\partial \mathbf{x}_t = -\partial g_{i^*,t}/\partial \mathbf{x}_t$.

\textbf{Step 3 (Isolating current pace $t_t$).}
Writing $t_s = t_t + (t_s - t_t)$ in Eq.~\eqref{eq:s_diff} gives
\[
  \frac{\partial T_w}{\partial \mathbf{x}_t}
  = \frac{\partial \tau_t}{\partial \mathbf{x}_t}
    + t_t \sum_{s > t}\frac{\partial g_{i^*,s}}{\partial \mathbf{x}_t}
    + R_{>t};
\]
substituting $\sum_{s > t} \partial g_{i^*,s}/\partial \mathbf{x}_t = -\partial g_{i^*,t}/\partial \mathbf{x}_t$ and $t_t = \tau_t / g_{i^*,t}$ yields Eq.~\eqref{eq:s_eq5}.
\end{proof}

\section{Online Slowdown Projection Under Co-Running Overlap (\S7)}
\label{app:slowdown_proj}

\begin{figure*}[t]
    \centering
    \includegraphics[width=0.69\textwidth]{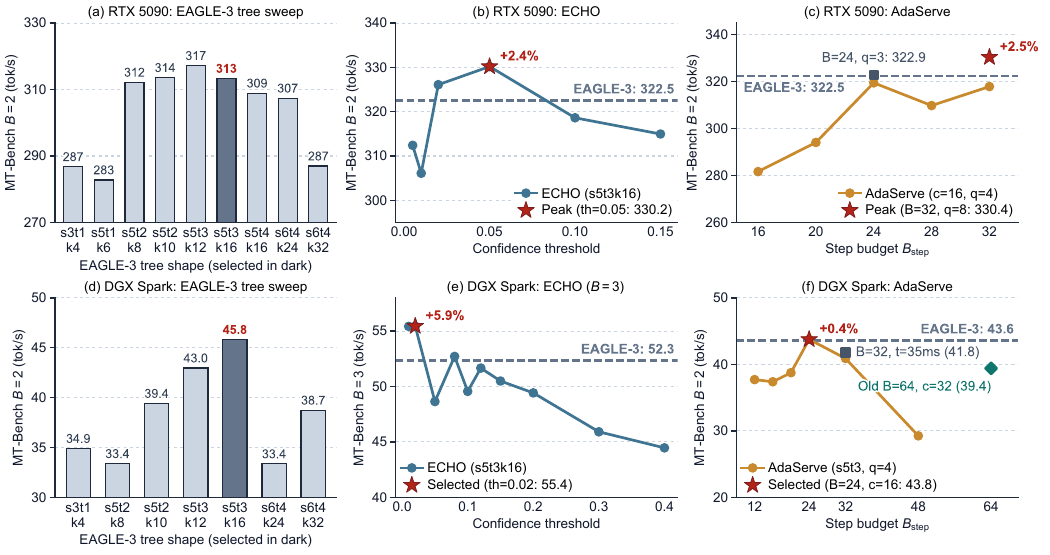}
    \vspace{-6pt}
    \caption{Offline MT-Bench baseline tuning on \texttt{llama.cpp} EAGLE-3 for (a--c)~RTX~5090 (6-bit Qwen3-14B) and (d--f)~DGX~Spark (4-bit Gemma4-31B): Stage~1 static tree sweeps (a, d) and Stage~2 ECHO/AdaServe sweeps atop \texttt{s5t3k16} (b, c, e, f). Dashed lines mark static \texttt{s5t3k16}; stars mark selected peaks.}
    \label{fig:app_mtbench_tuning}
    \vspace{-6pt}
\end{figure*}

At step $t$, each active workflow $w \in \{1,\dots,M\}$ evaluates Eq.~(8) on its own calls and prefill (no peers) and runs Algorithm~1 alone to obtain $\mathbf{x}_w^{\mathrm{solo}}$ and its current solo pace:
\begin{equation}
  t_w^{\mathrm{solo}} = \frac{\hat{\tau}_w^{\mathrm{solo}}(\mathbf{x}_w^{\mathrm{solo}})}{G_w(\mathbf{x}_w^{\mathrm{solo}})}.
  \label{eq:s_tsolo_pace}
\end{equation}
Let $W_w^{\mathrm{done}}$ and $\hat{W}_w^{\mathrm{rem}} = \mathbb{E}[\max_{i \in \mathcal{A}_w} D_i]$ (\S6) denote workflow $w$'s completed and expected remaining critical-path tokens, and $T_w^{\mathrm{pref}}$ its completed critical-path prefill time.
Its remaining and total projected solo completion times are
\begin{equation}
\begin{aligned}
  \hat{T}_w^{\mathrm{rem,solo}} &= t_w^{\mathrm{solo}}\,\hat{W}_w^{\mathrm{rem}}, \\
  \hat{T}_w^{\mathrm{solo}} &= t_w^{\mathrm{solo}}\,W_w^{\mathrm{done}} + T_w^{\mathrm{pref}} + \hat{T}_w^{\mathrm{rem,solo}}.
\end{aligned}
  \label{eq:s_Tsolo}
\end{equation}
Let $T_{\mathrm{ov}} = \min_{u \in \{1,\dots,M\}} \hat{T}_u^{\mathrm{rem,solo}}$ be the co-running overlap (in solo time) and $r_w(\mathbf{x}_t) = (\hat{\tau}_t(\mathbf{x}_t)/G_w(\mathbf{x}_t))/t_w^{\mathrm{solo}}$ be the instantaneous step slowdown.
Applying $r_w(\mathbf{x}_t)$ over $T_{\mathrm{ov}}$ and slowdown $1$ over the remaining solo tail $\hat{T}_w^{\mathrm{rem,solo}} - T_{\mathrm{ov}} \ge 0$ gives
\begin{equation}
  \hat{T}_w(\mathbf{x}_t)
  = T_w^{\mathrm{elap}} + \bigl(\hat{T}_w^{\mathrm{rem,solo}} - T_{\mathrm{ov}}\bigr) + T_{\mathrm{ov}}\,r_w(\mathbf{x}_t),
  \label{eq:s_Tshared}
\end{equation}
where $T_w^{\mathrm{elap}}$ is elapsed wall time since arrival.
Dividing Eq.~\eqref{eq:s_Tshared} by $\hat{T}_w^{\mathrm{solo}}$ yields
\begin{equation}
  \hat{S}_w(\mathbf{x}_t)
  = \frac{\hat{T}_w(\mathbf{x}_t)}{\hat{T}_w^{\mathrm{solo}}}
  = a_w + c_w\,\frac{\hat{\tau}_t(\mathbf{x}_t) / G_w(\mathbf{x}_t)}{t_w^{\mathrm{solo}}},
  \label{eq:s_slowdown}
\end{equation}
where
\begin{equation}
  a_w = \frac{T_w^{\mathrm{elap}} + \hat{T}_w^{\mathrm{rem,solo}} - T_{\mathrm{ov}}}{\hat{T}_w^{\mathrm{solo}}},
  \qquad
  c_w = \frac{T_{\mathrm{ov}}}{\hat{T}_w^{\mathrm{solo}}} > 0.
  \label{eq:s_ac}
\end{equation}
At the lagging workflow $k = \arg\max_w \hat{S}_w(\mathbf{x}_t)$, $a_k, c_k, t_k^{\mathrm{solo}}$ are fixed within step $t$. Differentiating Eq.~\eqref{eq:s_slowdown} at $\mathbf{x}_t$ gives
\begin{equation}
\begin{aligned}
  \frac{\partial \hat{S}_k}{\partial \mathbf{x}_t}
  &= \frac{c_k}{t_k^{\mathrm{solo}}\,G_k(\mathbf{x}_t)}
     \left(\frac{\partial \hat{\tau}_t}{\partial \mathbf{x}_t}
     - \frac{\hat{\tau}_t(\mathbf{x}_t)}{G_k(\mathbf{x}_t)}\,
       \frac{\partial G_k}{\partial \mathbf{x}_t}\right) \\
  &\propto \frac{\partial \hat{\tau}_t}{\partial \mathbf{x}_t}
     - \frac{\hat{\tau}_t(\mathbf{x}_t)}{G_k(\mathbf{x}_t)}\,
       \frac{\partial G_k}{\partial \mathbf{x}_t},
\end{aligned}
  \label{eq:s_eq12}
\end{equation}
since $c_k / (t_k^{\mathrm{solo}} G_k(\mathbf{x}_t)) > 0$ is fixed at $\mathbf{x}_t$. Discretizing Eq.~\eqref{eq:s_eq12} as in main paper Eq.~(6) yields Eq.~(12), $\Delta \hat{\Phi} \propto \Delta \hat{\tau}_t - (\hat{\tau}_t(\mathbf{x}_t)/G_k(\mathbf{x}_t))\,\Delta G_k$, which also preserves the exact sign of the finite difference $\Delta \hat{S}_k$ since $G_k(\mathbf{x}_t) + \Delta G_k > 0$.

\section{Exponential Complexity of Exact Global DP (\S3.2)}
\label{app:complexity}

Even offline for one workflow ($M{=}1$, $\Phi = T_w$) with full hindsight of the DAG $\mathcal{G} = \langle \mathcal{V}, \mathcal{E} \rangle$ ($n = |\mathcal{V}|$ calls, max antichain width $W$, output lengths $L_v \in [L_{\min}, L_{\max}]$), solving Eqs.~(1)--(3) via exact Bellman DP over remaining-work states $\sigma = (\mathbf{R}, \mathcal{G}_{\mathrm{rem}})$ visits every reachable state $\sigma \in \mathcal{S}(\sigma_0)$ and evaluates all $U^{b(\sigma)}$ joint actions per state ($b(\sigma) = |\mathcal{A}(\sigma)|$ active calls, $U \ge 2$ candidate budgets per call), taking $T_{\mathrm{DP}} = \sum_{\sigma \in \mathcal{S}(\sigma_0)} U^{b(\sigma)} C_\tau$ time ($C_\tau$: per-action transition cost).
The bounds below characterize exact Bellman DP tabulation rather than the intrinsic complexity of the problem.

\begin{proposition}[Global DP Complexity]
\label{prop:dp_complexity}
\leavevmode
\begin{enumerate}[leftmargin=*,nosep]
  \item \textbf{Lower bound:} There exist instances---a $b$-call fork stage with $L_i \ge L_{\min} \ge 3$ where each call admits budgets advancing $1$ or $2$ tokens per step---such that
  \begin{equation}
    T_{\mathrm{DP}} \ge \left(\frac{U L_{\min}}{2}\right)^{b} C_\tau.
    \label{eq:s_dp_lower}
  \end{equation}
  \item \textbf{Upper bound:} For any $n$-call DAG of maximum antichain width $W$,
  \begin{equation}
    T_{\mathrm{DP}} \le \left(\frac{n}{W} + 1\right)^{W} (U L_{\max})^{W} C_\tau.
    \label{eq:s_dp_upper}
  \end{equation}
\end{enumerate}
\end{proposition}

\begin{proof}
\textbf{Lower bound.}
Let $h = \lfloor (L_{\min} - 1) / 2 \rfloor \ge 1$.
Over $h$ steps, for any target progress vector $\mathbf{p} \in \{h, \dots, 2h\}^b$, choosing a $2$-token step $p_i - h$ times and a $1$-token step $2h - p_i$ times emits $2(p_i - h) + (2h - p_i) = p_i \le 2h < L_i$ tokens without terminating any call.
Distinct $\mathbf{p}$ thus yield $(h + 1)^b = \lfloor(L_{\min} + 1)/2\rfloor^b \ge (L_{\min}/2)^b$ distinct states with $b(\sigma) = b$, each evaluating $U^b$ actions, giving Eq.~\eqref{eq:s_dp_lower}.

\textbf{Upper bound.}
A state is fixed by its down-closed completed set $\mathcal{V}_{\mathrm{done}} \subseteq \mathcal{V}$ and remaining lengths $R_i \in \{1, \dots, L_{\max}\}$ on active calls ($|\mathcal{A}(\sigma)| \le W$).
By Dilworth's theorem, $\mathcal{G}$ partitions into $W$ chains of sizes $n_1, \dots, n_W$ ($\sum_c n_c = n$); since each down-closed set takes a prefix of $0, \dots, n_c$ calls per chain, AM--GM yields at most $\prod_{c=1}^{W}(n_c + 1) \le (n/W + 1)^W$ completed sets.
Multiplying by at most $L_{\max}^{W}$ remaining-length vectors and $U^W$ joint actions per state gives Eq.~\eqref{eq:s_dp_upper}.
\end{proof}

\noindent When $M$ workflows co-run, shared step latency couples all $B = \sum_{w=1}^{M} |\mathcal{A}_w|$ active calls, scaling the exponent in Eq.~\eqref{eq:s_dp_lower} from $b$ to $B$. For non-additive objectives (priority or max-slowdown), the Bellman state must also track per-workflow elapsed times, so the lower bound still holds while Eq.~\eqref{eq:s_dp_upper} no longer applies unchanged.

\vspace{-4pt}
\section{Offline Per-GPU Baseline Tuning (\S9.1)}
\label{app:baseline_tuning}

We tune all baselines offline per GPU on MT-Bench~\cite{mtbench} by maximizing aggregate output throughput (Figure~\ref{fig:app_mtbench_tuning}).
In Stage~1 ($B{=}2$), \texttt{s5t3k16} achieves the highest throughput on both RTX~5090 ($313.4$\,tok/s) and DGX~Spark ($45.8$\,tok/s), so we adopt it as the static anchor on both GPUs.
In Stage~2 atop \texttt{s5t3k16}, we sweep each dynamic baseline alongside a same-run \texttt{s5t3k16} reference (dashed lines, controlling for run-to-run variance) and select the highest-throughput configuration on each GPU.

\phm{Tuned hyperparameters.}
\begin{itemize}[leftmargin=*,nosep]
    \item \textbf{EAGLE-3}~\cite{eagle3} (e.g., \texttt{s5t3k16}): \texttt{steps} (\texttt{s}) is the draft tree depth, \texttt{topk} (\texttt{t}) is the branching factor per draft step, and \texttt{budget} (\texttt{k}) is the per-call verification token cap.
    \item \textbf{ECHO}~\cite{echo}: \texttt{threshold} is the layer-wise confidence gate that prunes draft depths whose maximum joint token probability falls below it.
    \item \textbf{AdaServe}~\cite{adaserve}: \texttt{B\_step} is the shared per-step batch verification budget, \texttt{cap} is the per-call token cap, \texttt{q} is the allocation quantum (tokens per goodput-pass increment), and \texttt{tpot} is the per-request target TPOT SLO.
\end{itemize}

\end{document}